\documentclass[10pt,twocolumn]{article}
\usepackage[a4paper,top=1.7cm,bottom=1.8cm,left=1.6cm,right=1.6cm,columnsep=0.6cm]{geometry}
\usepackage[T1]{fontenc}
\usepackage{mathptmx}
\usepackage[scaled=0.92]{helvet}
\usepackage{amsmath,amssymb}
\usepackage{graphicx}
\usepackage{xcolor}
\usepackage[super,sort&compress,comma]{natbib}
\usepackage[font=small,labelfont=bf,labelsep=space,justification=justified,singlelinecheck=false]{caption}
\usepackage{microtype}
\usepackage[colorlinks=true,linkcolor=black,citecolor=black,urlcolor=blue]{hyperref}
\hypersetup{
  pdftitle={Decoupling physical and key dimensions in quantum key distribution},
  pdfauthor={Anubhav Chaturvedi, Gustavo H. dos Santos, Carlos Jara, Gustavo Lima, Marcin Pawlowski}
}
\graphicspath{{figures/}}

\DeclareCaptionLabelSeparator{bar}{ $|$ }
\newif\ifshowchecks
\showcheckstrue

\usepackage[normalem]{ulem}
\newif\ifacceptedits
\accepteditsfalse

\newcommand{\SI}[1]{Supplementary Section~S#1}
\newcommand{\SIs}[1]{Supplementary Sections~#1}

\newcommand{\nsection}[1]{\par\medskip\noindent{\bfseries #1}\par\nobreak\smallskip\noindent\ignorespaces}
\newcommand{\msection}[1]{\par\smallskip\noindent\textbf{#1}\enspace\ignorespaces}
\newcommand{\aff}[1]{\textsuperscript{#1}}
\newcommand{\corr}{\textsuperscript{\ensuremath{\ast}}}
\newcommand{\eu}{\mathrm{e}}

\begin{document}

\twocolumn[{%
\begin{flushleft}
{\LARGE\bfseries Decoupling physical and key dimensions in quantum key distribution\par}
\vspace{8pt}
{\normalsize
Anubhav Chaturvedi\aff{1,2},
Gustavo H.~dos Santos\aff{3},
Carlos Jara\aff{3},
Gustavo Lima\aff{3}
\& Marcin Paw\l{}owski\aff{2,}\corr\par}
\vspace{4pt}
{\footnotesize
\aff{1}Faculty of Applied Physics and Mathematics, Gda\'nsk University of Technology, Gabriela Narutowicza 11/12, 80-233 Gda\'nsk, Poland.\\
\aff{2}International Centre for Theory of Quantum Technologies (ICTQT), University of Gda\'nsk, 80-308 Gda\'nsk, Poland.\\
\aff{3}Departamento de F\'{\i}sica, Universidad de Concepci\'on, 160-C Concepci\'on, B\'{\i}o B\'{\i}o, Chile.\\
%\corr e-mail: \href{mailto:marcin.pawlowski@ug.edu.pl}{marcin.pawlowski@ug.edu.pl}\par
}
\vspace{10pt}
\end{flushleft}
% ------------------------------------------------------------ SUMMARY (<=200 words)
{\bfseries\small
Quantum key distribution (QKD) creates cryptographic keys secured by the laws of physics\cite{bennett1984bb84,Ekert1991QuantumCryptography,Scarani2009,Xu2020}. High-dimensional (HD) QKD encodes photons in $D>2$ modes, increasing the key and the tolerable error rates\cite{BechmannTittel2000LargerAlphabets,Cerf2002DLevelQKD,Sheridan2010QuditSecurity,Cozzolino2019HDCommunication}. However, every additional mode brings extra noise, so HD QKD outperforms qubit-based QKD only over short distances\cite{Vagniluca2020TimeBin,Zahidy2024DeployedHDQKD}. With the key dimension fixed before transmission, this trade-off has been regarded as intrinsic. Nonetheless, here we show that this is actually not the case. We introduce a second sifting step that decouples the key dimension from the physical dimension. After the conventional basis sifting, Alice now announces a random subset of $d$ outcomes containing her symbol; Bob keeps the round only if his outcome is in it, so the key dimension $d$ is chosen after the measurement. This strategy keeps every correct detection and removes a fixed fraction of errors, at the cost of revealing $\log_2(D/d)$ bits. The resulting effect is that HD QKD can now also reach longer propagation distances than qubit-based QKD. Thus, confirming the intuitive idea that HD-QKD should have better performance in realistic scenarios. This second sifting strategy is tailored to work with any decoy-state BB84-like protocol generating composable secure finite-keys \cite{hwang2003,Lo2005,Ma2005}. Thus, it can be incorporated into any already deployed QKD system to increase its performance. For instance, considering realistic operating parameters of modern 4D-QKD systems, second sifting yields 70\% more net key from the same acquired data.}

\vspace{14pt}
}]

% ================================================================== MAIN TEXT
\noindent The number of modes used to encode a photon does not need to determine the dimension of the secret key extracted from it. In high-dimensional quantum key distribution (HD-QKD), each photon is encoded in $D>2$ optical modes, such as time bins, frequencies, transverse modes, or the cores of a multicore fiber \cite{Islam2017TimeBinQudits,Canas2017,Ding2017,Sit2017IntracityHDQKD}. The photon then forms a $D$-dimensional quantum system, known as a qudit. A measurement of a qudit has $D$ possible outcomes, so each detected photon can carry up to $\log_2 D$ bits of information, whereas a qubit carries at most one bit. In addition, high-dimensional protocols tolerate a larger quantum bit error rate (QBER) than qubit-based protocols \cite{BechmannTittel2000LargerAlphabets,Cerf2002DLevelQKD,Sheridan2010QuditSecurity,Cozzolino2019HDCommunication}.

However, these advantages appear to fade away with the loss inherent to light propagation. Each additional mode requires one more detector or detection window at the receiver, and every resolved outcome is exposed to background noise and detector dark counts. With the same background probability per resolved outcome, the total background grows linearly with $D$, and a background detection is wrong with probability $(D-1)/D$. This background penalty can outweigh the higher error tolerance and shorten the maximum key-distribution distance. For instance, in a recent experiment that tested a four-dimensional protocol and the two-dimensional BB84 protocol (2D-BB84)\cite{bennett1984bb84}, the four-dimensional protocol delivered 2.5 times the key rate of 2D-BB84 at 25\,km, but only 0.8 times the 2D-BB84 rate at 145\,km\cite{Vagniluca2020TimeBin}. This is the dimensionality trade-off of QKD: high-dimensional QKD systems give more key over short distances, whereas low dimensional ones reach farther. This effect has long been regarded as an intrinsic characteristic of QKD, because the key alphabet has one symbol per outcome. The key dimension therefore equals $D$.

Lower-dimensional properties of high-dimensional systems have been exploited before in quantum communications\cite{Doda2021,Kam2026,Ecker2019,Kanitschar2025}, but in each of these approaches the key dimension is still fixed by how the measurement procedure is implemented. What has been missing is a security framework\cite{Sheridan2010QuditSecurity} in which the physical dimension of the transmitted qudits and the dimension of the QKD key are independent variables, so that the final key dimension can be selected after data acquisition.

\begin{figure*}[t]
\centering
\includegraphics[width=\linewidth]{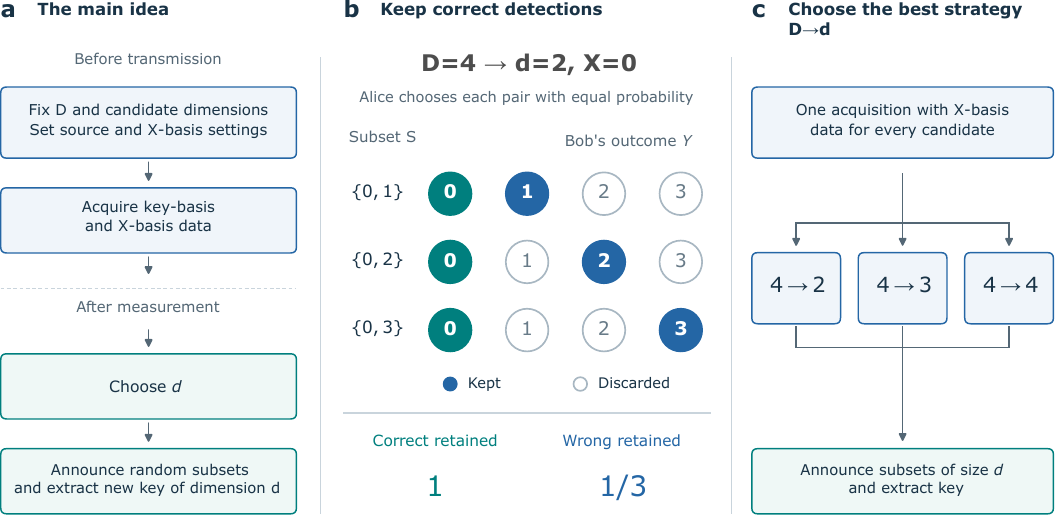}
\caption{\textbf{Second sifting lets the key dimension be chosen after the measurement.} \textbf{a},~Alice and Bob prepare and measure qudits of dimension $D$ and record the detections following closely the BB84 protocol. For security and for the implementation of the second sifting, a few extra states are adopted: the signal and decoy intensities are defined before the session, as well as the possibles $d$ to be used and their corresponding X-basis states. After data acquisition, Alice and Bob select $d$ using the X-basis rounds and a disclosed key-basis sample. \textbf{b},~Second sifting with $D=4$, $d=2$ and $X=0$. Alice chooses one of the three pairs that contain $X$, each with probability $1/3$. The correct outcome is kept for every pair, whereas each wrong outcome is kept for only one pair. The retention probabilities are therefore 1 and $1/3$. For uniform $X$, the announcement reveals one bit about it. \textbf{c},~With X-basis data for all three possible $d$, one session supports the following second sifting strategies: $4\to4$, $4\to3$ and $4\to2$ . Only the subsets of the selected strategy are announced, and the key is extracted. All announcements are public and are assumed to be known to the eavesdropper.}
\label{fig:concept}
\end{figure*}

Here we introduce such a framework, built on a new sifting step that we call second sifting. In the BB84 protocol, the sender (Alice) and the receiver (Bob) create the key, while discarding the experimental rounds in which different bases were used. Second sifting is a further public step, applied after basis sifting: Alice announces a random subset of $d$ outcomes (out of $D$) that contains the outcome corresponding to her state, and Bob keeps the round only if his outcome belongs to this subset. This rejects a fixed fraction of the wrong outcomes, retains every correct detection and reduces the key dimension of the kept rounds from $D$ to $d$. Before transmission, Alice and Bob need to specify the candidates $d$ they want to consider and the corresponding X-bases to test phase-errors on those dimensions $d$. After data acquisition, they select the optimal $d$ using the X-basis rounds and a disclosed key-basis sample (Fig.~\ref{fig:concept}a). Then, they apply second sifting to the remaining key rounds. The key rate is therefore adjusted through classical processing of the recorded data.

% ----------------------------------------------------------------------------- FIG 1

The possibility of choosing the key dimension after recording the data brings two main advantages. \emph{(i) Longer distances than 2D-BB84.} The method suppresses errors caused by imperfect devices, such as misalignment, as well as those caused by background and dark counts. This creates, in general, a positive net gain for the key generation rate. For instance, if one considers an optical error of 5$\%$ and composable finite-key security, one can show that a four-dimensional system now reaches distances 10\% farther than 2D-BB84. At 150\,km, this same 4D-QKD system extracts 1.7 times as much net key as it would without second sifting. \emph{(ii) The highest possible key rate.} The key dimension can be adapted to maximize the secret-key rate as the channel conditions change. The system uses a larger key dimension when the signal dominates and progressively smaller dimensions as loss and noise increase, allowing the same QKD system to use the most favorable key dimension across the transmission range. Thus, as we will also show, a high-dimensional system with second sifting can now tolerate a much larger optical error than previously assumed in the literature\cite{Cerf2002DLevelQKD,Sheridan2010QuditSecurity}.

% ----------------------------------------------------------------------------- SIFTING
\nsection{The second-sifting strategy}
After basis sifting, Alice holds the label $X\in\{0,\dots,D-1\}$ of her state and Bob holds his outcome $Y$. Because the announced subset is drawn uniformly from all size-$d$ subsets of the $D$ outcomes that contain $X$, a correct detection is always kept, whereas a wrong outcome is also kept, but now with probability $(d-1)/(D-1)$ (Fig.~\ref{fig:concept}b). Alice and Bob then relabel the $d$ outcomes of the subset to form the key. Let $Q$ be the gain (the probability that a pulse of a given mean photon number produces a detection when Alice and Bob both use the key basis) and $E$ the QBER before second sifting. With the strategy $D\to d$, the gain and QBER become
\begin{equation}
Q^{(d)}=Q\Big[1-\frac{D-d}{D-1}\,E\Big],\qquad E^{(d)}=\frac{(d-1)\,E}{D-1-(D-d)\,E},
\label{eq:sift}
\end{equation}
for any distribution of the errors (Methods; \SI{1}). The gain of correct detections, $Q(1-E)$, is unchanged, and the QBER drops by up to a factor $(D-1)/(d-1)$. For uniformly distributed $X$, the announcement reveals $\log_2(D/d)$ bits about $X$. This information cost reduces the symbol entropy from $\log_2 D$ to $\log_2 d$ (Methods; \SI{1}). The strategy $D\to D$, in which nothing is announced, is the standard HD-BB84 QKD protocol.

One QKD session can support several strategies $D\to d$ when their X-basis measurements are included in the acquisition (Fig.~\ref{fig:concept}c). The source settings, $D\to d$ strategies and measurement settings are fixed before transmission. $d$-dimensional X-basis rounds are used to bound the phase error for each considered $d$. Afterwards, Alice and Bob use these round outcomes and a disclosed sample of key-basis rounds to select $d$; the disclosed sample is discarded. Alice then announces subsets only for the selected strategy in the remaining key rounds. The security error is at most the sum of the $D\to d$ strategies errors (Methods; Supplementary Session S2-S4).

% ----------------------------------------------------------------------------- FIG 2
\begin{figure}[!b]
\centering
\includegraphics[width=\columnwidth]{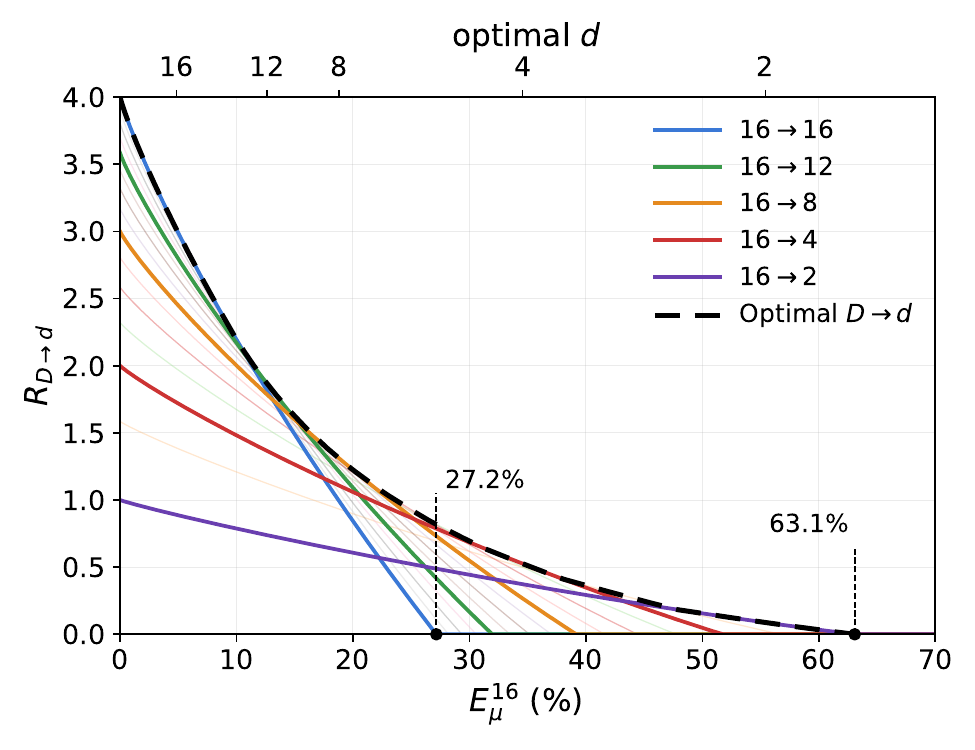}% PDF annotation: put figure bigger, increase numbers and axis titles, define the dashed lines in a legend (regenerate Fig2.pdf)
\caption{\textbf{The best second-sifting strategy follows the QBER.} Asymptotic secret-key bits per detection versus the QBER, for a 16-dimensional QKD system under uniform noise. Thin lines show all strategies $16\to d$, with $16\to16$, $16\to12$, $16\to8$, $16\to4$ and $16\to2$ highlighted. The dashed line is an adaptive strategy, which uses the best $d$ (top axis). The strategy $16\to16$ is the standard 16-dimensional BB84 protocol. As the QBER grows, the best key dimension decreases. Without second sifting, the key vanishes at a QBER of 27.2\%; with the new strategy, it vanishes at 63.1\% (Methods; \SI{2}).}
\label{fig:benchmark}
\end{figure}

% ----------------------------------------------------------------------------- FIG 3
\begin{figure*}[!h]
    \centering
        \begin{minipage}[t]{0.47\textwidth}\textbf{a}\par\includegraphics[width=\linewidth]{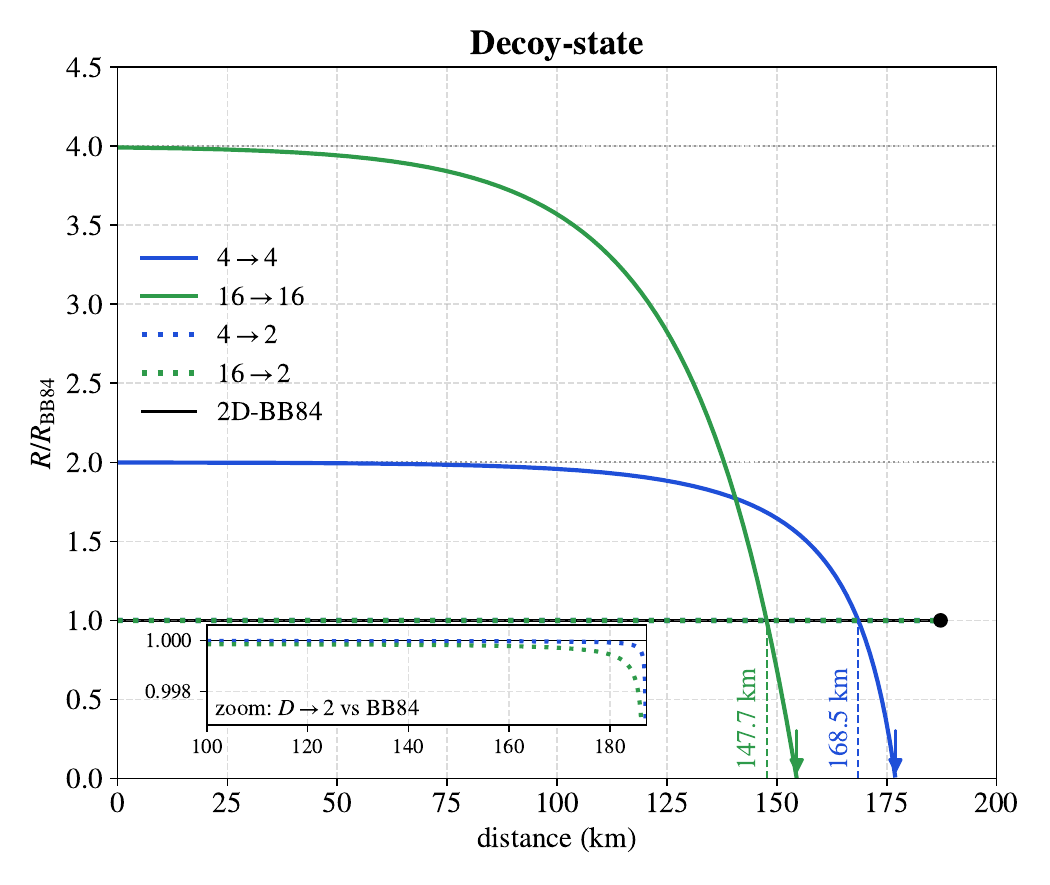}\end{minipage}
    \hfill
        \begin{minipage}[t]{0.47\textwidth}\textbf{b}\par\includegraphics[width=\linewidth]{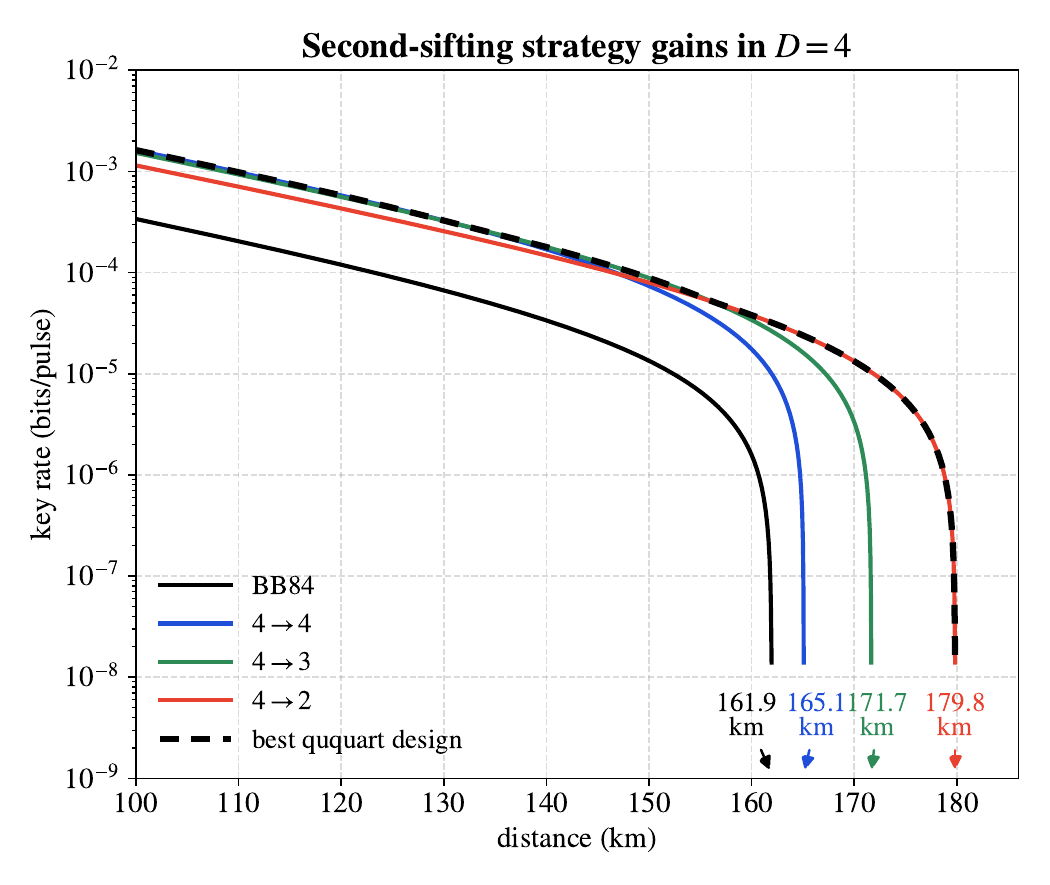}\end{minipage}
  
    \caption{\textbf{Asymptotic decoy-state key rates.} The model uses vacuum and $\nu=0.1$ decoys, dark-count probability $10^{-5}$ per detector, $f=1.1$ and a fibre loss of 0.2\,dB\,km$^{-1}$. The signal mean photon number is optimized for each strategy and distance. \textbf{a},~Key rate of four- and 16-dimensional QKD system strategies relative to that of 2D-BB84, without optical error. Without second sifting (strategies $4\to4$ and $16\to16$), the key rate is two and four times that of 2D-BB84 at short distances, falls below it at 168.5 and 147.7\,km, and vanishes at 177.0 and 154.5\,km, respectively. The strategies $4\to2$ and $16\to2$ follow closely the 2D-BB84 key rate up to its maximum distance of 187.2\,km (inset). \textbf{b},~Key rates per pulse of 2D-BB84 and of the strategies $4\to4$, $4\to3$ and $4\to2$, with 5\% optical error. The best strategy (dashed line) changes from $4\to4$ to $4\to3$ and then to $4\to2$ as the loss grows, and it reaches 179.8\,km, 11\% farther than 2D-BB84.}
    \label{fig:decoy}
\end{figure*}

% ----------------------------------------------------------------------------- KEY RATE
\nsection{Secret-key rate}
As in efficient BB84-type protocols, Alice and Bob extract the key from rounds in which both use the $Z$-basis. Complementary measurements bound the information that an eavesdropper (Eve) may have about those symbols\cite{Sheridan2010QuditSecurity,Tomamichel2012}. For second sifting, these measurements are mutually unbiased bases in dimension $d$, when using the strategy $D\to d$. The resulting phase-error bound applies to the kept rounds, conditioned on the subset announcement and Bob's acceptance (Methods; \SI{1}). With weak coherent pulses and the decoy-state method\cite{hwang2003,Lo2005,Wang2005,Ma2005,GLLP2004}, the asymptotic secret-key rate per pulse of the strategy $D\to d$ has the same form as in standard QKD\cite{Devetak2005,Canas2017}
\begin{multline}
R_{D\to d}\geq q\Big[Q_0^{(d)}\log_2 d-Q_\mu^{(d)}H_d\big(E_\mu^{(d)}\big)f\big(E_\mu^{(d)}\big)\\
+Q_1^{(d)}\big(\log_2 d-H_d(e_1^{(d)})\big)\Big],
\label{eq:rate}
\end{multline}
where $Q_\mu^{(d)}$, $Q_0^{(d)}$ and $Q_1^{(d)}$ are now the gains of the signal (mean photon number $\mu$), vacuum and single-photon pulses after second sifting (Methods; \SI{3}). Moreover, $E_\mu^{(d)}$ is the QBER of the signal pulses, and $e_1^{(d)}$ is the single-photon phase-error rate. The error-correction inefficiency is $f\geq1$, and $H_d(x)=-x\log_2[x/(d-1)]-(1-x)\log_2(1-x)$ is the generalized Shannon entropy for an alphabet of $d$ symbols. Finally, $q$ is the probability that a pulse is a signal pulse and that Alice and Bob both choose the $Z$-basis.

In the uniform-noise model, lowering $d$ reduces the key bits per retained detection and the bit and phase errors that enter $E_\mu^{(d)}$ and $e_1^{(d)}$. When the QBER is low, the first effect dominates and the standard strategy $D\to D$ gives more key; as the errors grow, the second effect dominates and lower key dimensions yield more key. We demonstrate this effect considering a 16-dimensional QKD scheme implementing different second sifting strategies in Fig.~\ref{fig:benchmark}. The key vanishes at a QBER of 27\% without second sifting, whereas the new strategy still produces key up to a QBER of 63\% (Methods; \SI{2}). Thus, in this case, second sifting more than doubles the tolerable QBER. The resulting rule is simple: choose the key dimension that maximizes the secret-key rate under the communication conditions that the QKD system had to operate with. 

% ----------------------------------------------------------------------------- PRACTICAL
\nsection{Practical decoy-state QKD}
The vast majority of deployed QKD systems rely on weak coherent states. To guarantee the security of such systems, one must adopt the decoy-state protocol, where Alice varies the mean photon number between a signal intensity and weaker decoy intensities to bound the single-photon contribution to equation~\eqref{eq:rate}\cite{hwang2003,Lo2005,Wang2005,Ma2005}. Second sifting is compatible with this method because equation~\eqref{eq:sift} holds for every mean photon number, so the decoy bounds apply directly to the kept rounds. We therefore can compare the traditional decoy-state 2D-BB84 protocol with its versions in dimension $D=4$ and $D=16$, while also applying the second sifting strategies to these protocols (Fig.~\ref{fig:decoy}). 

First, let us start our comparison assuming the simplest and ideal scenario where a QKD system has the same dark-count probability per detector, but have no optical misalignment. Figure~\ref{fig:decoy}a isolates the effect of dark counts. Without second sifting, the traditional decoy-state 4D-BB84 protocol gives twice the key rate of 2D-BB84 at short distances, but its QBER grows faster with loss. Its key rate therefore falls below that of 2D-BB84 at 168.5\,km and vanishes at 177.0\,km. With the strategy $4\to2$, only the dark counts that fall on two outcomes remain, and the key rate follows close to that of 2D-BB84, which has a maximum distance of 187.2\,km. Thus, second sifting extends the four-dimensional system's reach by 10.2\,km, or 5.8\%. The decoy-state 16D-BB84 protocol behaves in the same way on a larger scale (see the green and blue dashed lines in Fig.~\ref{fig:decoy}a). In this ideal scenario, the 2D-BB84 protocol still wins, but now reaches a distance that is only 0.43\,m farther than $4\to2$ and 3.04\,m farther than $16\to2$ (Methods; \SI{3}).

Figure~\ref{fig:decoy}b includes the misalignment of real devices, modeled as 5\% optical error (the probability that a detected photon reaches a wrong detector, spread equally over the wrong outcomes). In this uniform-noise model, second sifting suppresses optical errors along with dark counts, increasing the key rate and extending the reach. As the loss grows, the best strategy changes from $4\to4$ to $4\to3$ at 131\,km and to $4\to2$ at 156\,km. The maximum distance then increases from 165.1\,km for $4\to4$ to 179.8\,km. Note also that 179.8\,km corresponds to an 11\% increase in the distance achievable by the conventional 2D-BB84 protocol.

A real session is time limited, so its estimates fluctuate, and the key must remain secure. Composable finite-key security guarantees this and is the standard for modern QKD experiments\cite{TomamichelLeverrier2017}. The second sifting strategy is also compatible with the analysis of QKD with finite statistics, as shown in Theorem~1 of the Methods section. For $10^{13}$ emitted pulses, we compare acquisitions optimized separately for each strategy. With the optical error and dark counts of Fig.~\ref{fig:decoy}, the maximum distance of the 4D-BB84 protocol is 161.3\,km without second sifting. With second sifting, the distance increases to 164.1 and 171.3\,km with the strategies $4\to3$ and $4\to2$, respectively, compared with 156.3\,km for 2D-BB84. Thus, it reaches a distance 10\% farther (\SI{4}). For the strategy $4\to2$ at 150\,km, our finite-key bound gives 360 million secret bits, compared with 214 million for $4\to4$ from the same data. This is 1.7 times as much key, after accounting for the sacrificed sample (Methods; \SI{4}).

% ----------------------------------------------------------------------------- BUDGET
\nsection{Tolerable optical error}
The comparisons above assume the same optical error in every system operating in different dimensions $d$. In a real platform, this error may grow with the number of modes, and no single scaling law describes this growth.
% ----------------------------------------------------------------------------- FIG 4
\begin{figure}[t]
\centering
\includegraphics[width=\columnwidth]{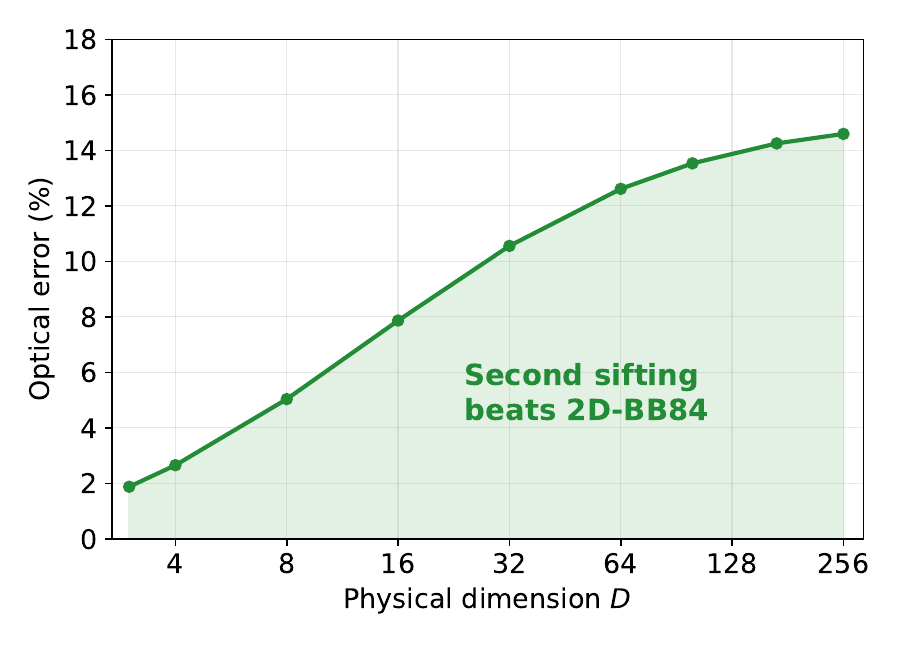}
\caption{\textbf{The optical-error budget for outperforming 2D-BB84.} The maximal tolerable optical error, defined as the largest optical error at which a $D$-dimensional system with second sifting still reaches 183.5\,km, is given by the points on the dark green line (used as a guide to the eye). This specific distance corresponds to the maximum distance that the 2D-BB84 protocol reaches while operating with only 1\% of misalignment (see Methods and \SIs{S5 and S6} for the data analysis). At this distance, the best strategy is $D\to2$ for every $D$ considered. Any QKD system operating in the green zone will reach farther distances than 2D-BB84, when adopting second sifting strategies. This curve is not particular to the parameters of our calculations. It represents a phenomenological effect that will be present in any other link configuration.}
\label{fig:budget}
\end{figure}
Figure~\ref{fig:budget} therefore addresses the reverse question: how large an optical error can a $D$-dimensional system with second sifting have and still reach as far as decoy-state 2D-BB84 with a very low optical error of 1\%? The maximal tolerable optical error is given by the points on the dark green line in Fig.~\ref{fig:budget} (used as a guide to the eye). At this distance, the best strategy is $D\to2$ for every $D$ considered. The maximal tolerable error is 2.7\% for $D=4$ and rises to 7.9\% for $D=16$ and 14.6\% for $D=256$. The boundary gives a device-design target: any QKD system operating in the green zone will reach farther distances over the 1\%-error 2D-BB84 reference protocol, while adopting second sifting strategies. This shows the broad relevance of our new strategy, as it has a wide zone of applicability to improve the performance of QKD systems. Now, adding more modes reduces the threshold QKD distance only if the resulting optical error exceeds the green line. In practice, for instance, in the 4D-BB84 experiment of ref.~\citenum{dosSantos2026} over installed multicore-fibre links, with 10.7\,dB of loss, the generated key rate would be 75--78\% higher with the strategies $4\to3$ and $4\to2$ (Methods; \SIs{S5 and S6}).

% ----------------------------------------------------------------------------- ONE-WAY LIMIT

\nsection{Second sifting enables one-way key extraction}

We show that second sifting can yield a secret key where forward one-way key extraction alone yields none (\SI{7}). Consider a six-dimensional isotropic state $\rho_6(v)=v|\Phi_6\rangle\langle\Phi_6|+(1-v)I_{36}/36$, where $|\Phi_6\rangle=6^{-1/2}\sum_{i=0}^{5}|i,i\rangle$. Here $I_{36}$ is the identity on the joint system. The visibility $v$ is the maximally entangled state weight and $1-v$ the white-noise fraction. We take $v = 4/7$. This state admits an explicit symmetric extension, the one associated with optimal symmetric universal cloning. An eavesdropper can therefore hold a system whose correlations with Alice are identical to Bob's \cite{Werner1998}, so the forward one-way secret-key rate is exactly zero, even under collective processing of arbitrarily many pairs \cite{moroder2006,myhr2009}. After $6 \to 2$ second sifting, the retained pairs (a fraction $5/7$) are two-qubit isotropic states $\rho_2(4/5)$ with $10\%$ error in both the key and phase bases. One-way error correction and privacy amplification with reconciliation inefficiency $f = 1.1$ then give a positive asymptotic rate of $R \geq \tfrac{5}{7}\left[1 - 2.1\, h_2(0.1)\right] \approx 0.0108$ bits per original matched key-basis pair, where $h_2$ is the binary entropy. Bob's acceptance message is essential: Alice's subset announcement alone leaves the symmetric extension intact, whereas Bob's feedback breaks Eve's ability to imitate him. Error rejection through second sifting thus does more than improve an already positive key rate; it can turn a state with no one-way key into a useful key source.

% ----------------------------------------------------------------------------- DISCUSSION
\nsection{Discussion}
Second sifting separates two quantities that QKD has always tied together: the dimension of the qudits that a QKD system prepares and measures, and the dimension of the key it distills. The first is set before the transmission; the second can now be chosen after the measurement, from the recorded outcomes. Classical links adapt their modulation to the channel in a similar way\cite{Goldsmith1997}; here the adaptation acts on quantum data that have already been recorded, and the key remains secure whichever key dimension is chosen. Separating the two dimensions does more than increase the amount of key: through Bob's acceptance message, it can make key extraction possible from correlations that yield none under any protocol restricted to one-way communication from Alice to Bob.

Therefore, the design question for future QKD hardware changes: beyond operating in higher dimensions, the hardware must also be able to select the number of modes to be sent and resolved. As shown in Methods, when $D$ is even, the $d$-dimensional complementary tests are straightforward to construct and can be readily implemented in QKD schemes based on $D\times D$ multiport beam splitters, which are now routinely fabricated as integrated photonic circuits.

HD-QKD platforms encoding in time, path or frequency\cite{Zahidy2024DeployedHDQKD,dosSantos2026,Vagniluca2020TimeBin,Guerrero2026} can then use second sifting. For commercial networks, in which decoy-state 2D-BB84 is the standard\cite{Xu2020}, such high-dimensional QKD systems can now serve short links with higher key rates than 2D-BB84, and extend the reach beyond 2D-BB84 when optical errors are present. Second sifting turns the key dimension of a QKD link from a compromise fixed in advance into a choice made from the measured data, link by link and session by session.

\msection{Acknowledgements.} This work was supported by the National Science Centre (NCN), Poland (grant Nos. UMO-2023/05/Y/ST2/00005 and UMO-2022/44/C/ST2/00081), the Agencia Nacional de Investigación y Desarrollo (ANID), Chile, through FONDECYT (grant No. 1231940), and Anillo Project ATE250003.

\renewcommand{\bibsection}{\nsection{References}}
\bibliographystyle{naturemag}
\bibliography{mainbib_v2}

% ================================================================== METHODS (v7)
% Included after the reference list. Each paragraph cites its Supplementary
% section once, at the end. Terminology follows the main text: subset (not
% support), strategy D->d, test rounds, gain, QBER, phase-error rate.
% v7: BB84 converse (Theorem 2) removed with former Fig. 4a; decoy model,
% finite-key designs and tolerable optical error updated to the new figures.
\nsection{Methods}
\msection{Protocol.}
Alice prepares phase-randomized weak coherent pulses with intensity $\lambda\in\{\mu,\nu,0\}$, encoding a qudit in $D$ modes. Source intensities, setting probabilities, candidate strategies and their X-basis settings are fixed before transmission. Alice and Bob independently choose their preparation and measurement settings from this schedule, and Bob records each outcome before announcements. They then announce the bases and intensities. They reveal the outcomes of X-basis rounds with matching subset settings to bound each second sifting strategy phase error. They also reveal a sample of matched key-basis rounds for estimating the key-basis gains and errors and selecting the strategy. The sample labels are assigned independently to otherwise identical preparations and disclosed only after detection; the sampled rounds are discarded. Each candidate strategy has a fixed dimension $d$, acceptance region $\mathcal Q_d$, leakage cap $\lambda_{{\rm EC},d}$ and output length $\ell_d$, all specified before transmission. A predeclared rule uses the public data to select one strategy. On the remaining key rounds, Alice announces a subset $S\ni X$, uniformly chosen, and Bob announces whether $Y\in S$. Their retained counts must lie in the acceptance region $\mathcal Q_d$. They then correct errors with leakage at most $\lambda_{{\rm EC},d}$, verify agreement and extract the fixed length $\ell_d$. Please see the Supplementary Material for details into the topics covered in this Methods.

\msection{Retention law and information cost.}
Of the $\binom{D-1}{d-1}$ subsets containing $X$, $\binom{D-2}{d-2}$ contain any given $y\neq X$; their ratio is $(d-1)/(D-1)$, whereas $X$ lies in all of them. Summing over the joint table of prepared symbols and outcomes gives equation~\eqref{eq:sift}, for every intensity and every photon-number component. The same law holds for any family in which every pair of symbols lies in the same number of subsets, such as the lines of an affine plane of order $q$ ($D=q^2$, $d=q$), where a wrong symbol lies on exactly one of the $q+1$ lines through $X$. For uniform $X$ and a subset drawn uniformly among those containing it, $P(x|S)=1/d$ for every $x\in S$, so that $I(X;S)=\log_2(D/d)$ (\SI{1}).

\msection{Phase error inside the subsets.}
To bound Eve's information after second sifting, we first identify the quantum state conditioned on the subset announcement and Bob's acceptance. In the equivalent entanglement-based description, let $\rho_{AB}$ be the normalized single-photon state of Alice and Bob conditional on passing the common receiver filter. Let $r$ be the number of subsets containing each symbol and let $P_S=\sum_{x\in S}|x\rangle\langle x|$. Alice's subset choice is represented by $A_S=P_S/\sqrt r$, with $\sum_S A_S^\dagger A_S=I$; Bob's acceptance is represented by $P_S$. Their joint operation keeps the unnormalized state
\begin{equation}
\sigma^{S}=(A_S\otimes P_S)\,\rho_{AB}\,(A_S\otimes P_S)^{\dagger}.
\label{eq:instrument}
\end{equation}
Its trace is the probability of announcing and accepting $S$, conditional on passing that filter; dividing by this trace gives the conditional state. The diagonal filters commute with the key-basis measurement, so they also describe subset selection after the outcomes have been recorded. Its phase-error rate is the disagreement probability in complementary $X$ bases within the subset. In the X-basis rounds of a subset $S={s_{0},...,s_{d-1}}$, Alice prepares the states of a mutually unbiased basis with respect to $|s_j\rangle$, for example $|\chi_{S,k}\rangle=d^{-1/2}\sum_j\eu^{2\pi\mathrm{i}jk/d}|s_j\rangle$, and Bob measures in the same basis. In the entanglement-based description, these preparations correspond to Alice measuring her system in the complex-conjugate basis. Decoy-state estimation bounds the single-photon disagreement rate in these complementary rounds. Random sampling then bounds the phase-error rate of the retained single-photon key rounds. This estimate is valid because, given $S$, the average single-photon state that Alice sends is the same $P_S/d$, and Bob's X-basis measurements of the subset sum to a known multiple of $P_S$. The Z- and X-basis rounds therefore sample the same filtered state with probabilities independent of that state. For the balanced schedules used here, their probability ratio is independent of $S$, so pooling the subsets preserves the random partition, with $S$ retained as a public label. This remains valid under coherent attacks (\SI{1}).

\msection{X-basis settings for the subsets.}
For even $D$, all pairs of the $D$ symbols can be partitioned into $D-1$ matchings, each of which pairs every symbol once. For each matching, the states $(|a\rangle\pm|b\rangle)/\sqrt2$ form a complete basis. Measuring these bases gives $D-1$ settings that cover every pair. For $D=q^2$, each of the $q+1$ parallel classes of the affine plane partitions the symbols into $q$ lines. The Fourier bases within those lines together form a complete basis, so $q+1$ settings cover every line. For the four-dimensional ternary strategy, Alice chooses one of the four triples and prepares its Fourier states. Bob chooses a triple independently; its three Fourier states and the excluded key-basis state form a complete measurement. An X-basis  round contributes to a subset's phase-error estimate only when Alice's and Bob's settings match it. Conditional on the chosen family of X-basis settings, the matching probabilities are $1/3$ for $4\to2$ and $1/4$ for $4\to3$. They determine how many rounds are available and enter the finite-key rate. We bound the security error of every strategy using the common public estimation data. Since the rule selects exactly one second sifting strategy, its possible choices define disjoint events. Summing the security bounds over those events bounds the error of the adaptive protocol by the sum of the candidate strategies errors (\SI{4}).

\msection{Uniform-noise model.}
Figure~\ref{fig:benchmark} uses a single-photon model with correct-signal weight $s$, uniform background $y$ per outcome and $x=y/s$. The retained state is isotropic, so its bit and internal phase-error rates are equal. Its unclipped rate per pre-sifting detection is $\frac{1+dx}{1+Dx}[\log_2d-(1+f)H_d((d-1)x/(1+dx))]$, with $f=1.1$; Alice and Bob abort when this expression is nonpositive. After removing the common factor $1/(1+Dx)$, the rate numerator is strictly concave in $d$ and has a negative mixed derivative in $d,x$. Increasing the background therefore favours smaller dimensions; each pair of adjacent rate curves crosses once. The crossing points are ordered and occur at positive rate, so the best dimension decreases one step at a time until the binary rate vanishes. For $s$ proportional to transmission, a common reduction in $y$ shifts every distance threshold by the same amount (\SI{2}).

\msection{Decoy-state model of Fig.~3.}
Figure~\ref{fig:decoy} applies the two-decoy bounds of ref.~\citenum{Ma2005} to the gains and QBERs after second sifting, given by equation~\eqref{eq:sift} for each intensity. The vacuum yield in the $d$ resolved outcomes of a subset is $Y_0^{(d)}=(d/D)\,Y_0$. The signal and decoy gains then give the lower bound
\begin{equation}
Q_1^{(d)L}=\frac{\mu^2\eu^{-\mu}}{\mu\nu-\nu^2}\Big[Q_\nu^{(d)}\eu^{\nu}-\frac{\nu^2}{\mu^2}Q_\mu^{(d)}\eu^{\mu}-\frac{\mu^2-\nu^2}{\mu^2}Y_0^{(d)}\Big]_+,
\label{eq:Q1L}
\end{equation}
where $[x]_+=\max\{x,0\}$. For $Y_1^{(d)L}>0$, the single-photon phase-error rate is bounded by
\begin{equation}
e_1^{(d)U}=\frac{E_\nu^{X}Q_\nu^{X}e^\nu-e_0Y_0^{X}}
{\nu Y_1^{(d)L}},\qquad Q_1^{(d)L}=\mu e^{-\mu}Y_1^{(d)L},
\end{equation}
where $e_0=(d-1)/d$ and the superscript $X$ denotes the X-basis rounds of the subsets. The X-basis gains in this expression are normalized to the same subset filter as the key gains; the known probabilities of the X-basis settings and of their matching are removed before using the common single-photon yield. When $Y_1^{(d)L}=0$, its single-photon privacy contribution is zero. Otherwise, the error upper bound enters the rate through $H_d^{\uparrow}$, so an uninformative bound gives zero single-photon privacy. The vacuum contribution is $Q_0^{(d)}=e^{-\mu}Y_0^{(d)}$.

In Fig.~\ref{fig:decoy}, replacement background has probability $y=10^{-5}$ per physical outcome. With $\gamma_D=1-Dy$, $c_d=(d-1)/(D-1)$ and $a_d=1-(1-c_d)e_{\rm opt}$, the retained gain and error gain at intensity $\lambda$ are
\begin{equation}
\begin{aligned}
Q_\lambda^{(d)}&=a_d\gamma_D(1-e^{-\lambda\eta})+dy,\\
T_\lambda^{(d)}&=c_de_{\rm opt}\gamma_D(1-e^{-\lambda\eta})+(d-1)y.
\end{aligned}
\end{equation}
The optical signal error is distributed uniformly over the wrong outcomes, with the same internal bit and phase statistics. The signal intensity is optimized in $(0.1,1]$ for each strategy and distance. Panel b includes $q=0.8(0.9)^2=0.648$ to express the rates per emitted pulse; this common factor cancels from the ratios in panel a. With $4\to3$ included, the best four-dimensional design changes at 163.5 and 172.5\,km without optical error, and at 131.1 and 156.1\,km with 5\% error.

For a channel acting identically on all modes, second sifting and precommitting the same $D$-mode receiver to one $d$-element subset give equal gains and QBERs. A receiver built for $d$ modes instead has signal factor $1-dy$ rather than $1-Dy$. At zero optical error its specified two-decoy rate is slightly larger, by 0.43\,m of maximum distance for $4\to2$ and 3.04\,m for $16\to2$ against BB84. This difference vanishes in the additive low-background approximation. With the same optical error in each physical dimension, second sifting reduces the retained error and can extend the reach beyond BB84, as in panel b. \SI{3} derives both comparisons and states the source choices required for an adaptive selection from one acquired record.

\msection{Composable finite-key security.}
A composably secure key remains secure when used in another cryptographic protocol.
We assume a phase-randomized source whose photon-number states are independent of intensity. The calibrated receiver applies a basis-independent filter that accepts exactly one detected photon across all $D$ modes. A characterized photon-number-resolving receiver that responds identically to every mode implements this filter after common loss, including mode-independent detection inefficiency.

Let $t$ denote the public record of counts and announcements. Applying the two-decoy bounds to the counts kept by second sifting gives lower bounds $M_0^{(d)L}(t)$ and $M_1^{(d)L}(t)$ on the number of vacuum and single-photon detections in the signal key data. Random sampling of the X-basis rounds of the subsets bounds the single-photon phase-error rate. For the entropy calculation, $e_1^{(d)U}(t)$ is this estimate capped at $(d-1)/d$, where the single-photon privacy contribution vanishes. The vacuum and single-photon counts then give the entropy bound
\begin{equation}
\begin{aligned}
\mathcal H_d(t)={}&M_0^{(d)L}(t)\log_2 d\\
&+M_1^{(d)L}(t)\Big[\log_2 d-H_d^{\uparrow}\!\big(e_1^{(d)U}(t)\big)\Big],
\end{aligned}
\label{eq:Hd}
\end{equation}
where $H_d^{\uparrow}$ equals $H_d$ up to $(d-1)/d$ and $\log_2 d$ beyond. Conditional on the announced subset, a vacuum emission leaves Alice's symbol uniform and unknown to Eve.

\textit{Theorem 1 (composable finite-key security).} Fix a candidate dimension $d$ with the source, receiver and X-basis rounds above. Before transmission, choose an acceptance region $\mathcal Q$, a leakage cap $\lambda_{\rm EC}$ and an output length. If the count estimation and the phase-error sampling fail with probabilities at most $\varepsilon_{\rm PE}$ and $\varepsilon_{\rm samp}$, every non-negative integer key length satisfying
\begin{equation}
\ell_d\le\Big\lfloor\inf_{t\in\mathcal Q}\mathcal H_d(t)-\lambda_{\rm EC}-\Delta\Big\rfloor
\label{eq:finitekey}
\end{equation}
is composably secure against coherent attacks, with
\begin{equation*}
\begin{aligned}
\varepsilon_{\rm tot}\le{}&2\sqrt{\varepsilon_{\rm PE}+\varepsilon_{\rm samp}}+2\varepsilon_{\rm ch}\\
&+\varepsilon_{\rm PA}+\varepsilon_{\rm cor}+\varepsilon_{\rm auth}.
\end{aligned}
\end{equation*}
Here $\varepsilon_{\rm ch}$ is the smoothing parameter; $\varepsilon_{\rm PA}$, $\varepsilon_{\rm cor}$ and $\varepsilon_{\rm auth}$ are the privacy-amplification, correctness and authentication errors. The overhead includes smoothing, verification, two public bits for the verification result and final decision, and privacy amplification:
\begin{equation*}
\begin{aligned}
\Delta={}&\left\lceil\log_2\frac{2}{\varepsilon_{\rm ch}^2}\right\rceil
+\left\lceil\log_2\frac{1}{\varepsilon_{\rm cor}}\right\rceil+2\\
&+\left\lceil2\log_2\frac{1}{\varepsilon_{\rm PA}}\right\rceil.
\end{aligned}
\end{equation*}

We treat every multiphoton signal as known to Eve, so only vacuum and single-photon emissions contribute to equation~\eqref{eq:Hd}. When the statistical bounds hold, the phase-error estimate limits the number of possible error strings in the complementary basis. The entropic uncertainty relation\cite{Tomamichel2012} converts this limit into a lower bound on the single-photon smooth min-entropy. After subtracting the information revealed by error correction and verification, privacy amplification extracts the key\cite{TomamichelLeverrier2017,Wiesemann2026}. 

Taking the infimum over $\mathcal Q$ ensures that every accepted data set supports the chosen key length. The adaptive rule selects among these fixed-length protocols using their common public estimation transcript. Restricting each protocol to its selection event and adding the disjoint branches bounds the adaptive security error by the sum of the second sifting strategies errors, with authentication charged once. Authentication consumption is subtracted from $\ell_d$ to give the net key. 

The finite designs use $N=10^{13}$ emitted pulses, 5\% optical error and $y=10^{-5}$ per resolved outcome, with intensities, acceptance regions and key lengths fixed before the session. They accept exactly one detected photon; the asymptotic distance model of Fig.~\ref{fig:decoy} accepts at least one surviving signal photon. In both calculations, background replaces a signal with the specified probability (\SI{4}).

\msection{Tolerable optical error.}
For Fig.~\ref{fig:budget}, the reference is the optimized two-decoy BB84 distance at 1\% optical error, 183.5384\,km. We use the same $f=1.1$, $y=10^{-5}$, decoys and transmission model as Fig.~\ref{fig:decoy}. At that reference distance, we optimize the signal intensity for each retained dimension and find the optical error at which the largest rate becomes zero. For every physical dimension shown, the limiting strategy is $D\to2$. Its signal error is $e_{\rm opt}/[D-1-(D-2)e_{\rm opt}]$, while its retained signal fraction and background remain in the gain. The resulting budgets are 2.654\% at $D=4$, 7.866\% at $D=16$ and 14.593\% at $D=256$. A tenfold reduction of $y$ moves the BB84 reference approximately 50\,km farther and changes these budgets by less than 0.19 percentage points over the plotted dimensions (\SI{5}).

\msection{Second sifting applied to reported data.}
In the four-core fibre experiment of dos Santos \emph{et al.}, each key state spans all four cores\cite{dosSantos2026}. Applying the classical retention law of Eq. (1) to the measured error count of the 10-dB finite-key session gives, for $4\to2$, a retention rate $Q^{(d)}/Q=98.596\%$, the expected fraction of key-basis detections kept after second sifting, and a retained QBER of 0.712\%. 

To project the secret-key rate on the installed four-core link, we also need the single-photon contribution and its retained phase error. We use the central values of $Q_\mu,E_\mu,Q_1^L,e_1^U,\mu$ given in Table~V of ref.~\citenum{dosSantos2026}. We model the single-photon state as isotropic, with common full-alphabet key and phase error $e_1^U$, and take $f=1.05$ and a per-mode dark-count probability of $3.81\times10^{-6}$. If $F_d$ is the asymptotic rate expression before acquisition probabilities, the projected rate is $R_4^{\rm reported}F_d/F_4$. Relative to the reported $6.04\times10^{-5}$ bits per pulse, this gives $1.057\times10^{-4}$ for $4\to3$ and $1.077\times10^{-4}$ for $4\to2$, gains of 75\% and 78\%, respectively. \SI{6} derives these thresholds and the three core-phase settings for the binary X-basis measurements.

We also analyze the experiments of Ref. 9 in \SI{6}. For the 7.9\% QBER reported at 145\,km by Vagniluca \emph{et al.}, the retention law gives 94.733\% of retention rate and a retained QBER of 2.780\% for $4\to2$.

\msection{Data availability.}
Numerical tables reconstructed from the stated models, the data for Fig.~\ref{fig:budget} and the finite-design calculations are included as Supplementary Data. The cited experiments supply the measured inputs; the new curves are calculated from the models specified here.

\msection{Code availability.}
The calculation scripts and their dependencies are included as Supplementary Code. They reproduce the model tables, the optical-error budgets, the finite-design forecasts and the central-value experimental projections.

\msection{Competing interests.} The authors declare no competing interests.

\msection{Additional information.} Supplementary Information is available for this paper.

\end{document}

\begin{center}
{\Large\bfseries Supplementary Information\par}\vspace{6pt}
{\large\bfseries Decoupling physical and key dimensions in quantum key distribution\par}\vspace{6pt}
Anubhav Chaturvedi, Gustavo H.~dos Santos, Carlos Jara, Gustavo Lima and Marcin Paw\l{}owski
\end{center}

The derivations follow the operation described in the main text. Section S1 establishes which detections survive and which X-basis measurements bound their secrecy. Section S2 explains the ordered changes of key dimension in uniform noise. Section S3 derives the decoy-state rate and the receiver comparison. Section S4 gives the complete finite-count construction and security proof. Sections S5 and S6 turn those results into an optical-error budget, projections from reported measurements and explicit four-port X-basis settings. Section S7 gives a six-dimensional state for which second sifting enables forward one-way key extraction.

{\small\tableofcontents}
\clearpage
\section{Second sifting and the measurements that secure it}\label{sec:protocol}

Second sifting changes the alphabet used for the key after the quantum measurements have been made. Its classical action is simple: Alice announces a subset containing her symbol, and Bob discards an outcome outside that subset. To determine the secret key, we need both the statistics of this selection and complementary measurements on the state that it retains. We derive these in that order. Throughout, $D$ is the number of physical modes, $d\in\{2,\ldots,D\}$ is the number of retained symbols, and logarithms are base two unless written as $\ln$. We call the computational basis $Z$ the key basis and call the complementary basis within each retained subset the X basis. X-basis rounds are the pulses prepared and measured in these complementary settings; their outcomes estimate the phase error. Before transmission, Alice and Bob fix the candidate dimensions, their X-basis ensembles and the setting probabilities. They independently choose the preparation and measurement settings for individual pulses. After acquiring these data, they select the key dimension from the candidates and announce subsets on the remaining key rounds.

\subsection{Retention and the public announcement}
Alice's symbol is $X\in\{0,\ldots,D-1\}$. Bob has either an outcome $Y$ in this alphabet or no detection. After detections and bases have been announced, Alice draws a $d$-element subset $S$ uniformly from those containing $X$. Bob announces whether $Y\in S$; on acceptance, both use the same public ordering of $S$ to relabel their symbols. The subset and the acceptance flag are part of Eve's information.

For a correct pair, $Y=X$, every eligible subset contains Bob's outcome. For a fixed wrong pair, $x\ne y$, there are $\binom{D-1}{d-1}$ possible announcements and $\binom{D-2}{d-2}$ that also contain $y$. Thus
\begin{equation}\label{eq:pair-retention}
 \Pr(Y\in S\mid X=Y)=1,\qquad
 \Pr(Y\in S\mid X=x,Y=y)=\frac{d-1}{D-1}\quad(x\ne y).
\end{equation}
The second probability is the same for every erroneous pair. We can therefore sum it against any joint distribution of $X,Y$ without assuming uniform noise.

For a fixed intensity and matched key-basis setting, let $Q$ denote the detection probability per trial and $E$ the quantum bit error rate (QBER), namely the fraction of detected symbols for which $X\ne Y$. Thus $T=QE$ is the probability of a detection with $X\ne Y$. Correct detections contribute $Q-T$ before and after second sifting; erroneous detections contribute $(d-1)T/(D-1)$ afterward. Consequently,
\begin{align}\label{eq:retention-law}
 Q^{(d)}&=Q-\frac{D-d}{D-1}T,&
 T^{(d)}&=\frac{d-1}{D-1}T,\\
 E^{(d)}&=\frac{T^{(d)}}{Q^{(d)}}
 =\frac{(d-1)E}{D-1-(D-d)E}.\nonumber
\end{align}
These identities hold separately for each source intensity and photon number because the subset is drawn by the same rule in each case. If a finite record contains $C$ correct and $W$ wrong pairs, all $C$ correct pairs survive exactly. With independent subset draws, the number of retained wrong pairs is binomial with parameters $W$ and $(d-1)/(D-1)$. Equation~\eqref{eq:retention-law} describes probabilities, or conditional expected counts; the finite analysis uses the actual retained counts.

The same calculation applies to a smaller family $\mathcal S_d$ of $d$-element subsets when every symbol occurs in $r$ subsets and every distinct pair occurs in $\lambda$ subsets. Such a family is balanced: every symbol and every wrong pair are treated equally by the subset choice. For a fixed $x$, counting pairs $(y,S)$ with $y\ne x$ and $x,y\in S$ gives
\begin{equation}
 r(d-1)=\lambda(D-1).
\end{equation}
Uniform choice among the $r$ subsets containing $x$ therefore retains each wrong pair with probability $\lambda/r=(d-1)/(D-1)$. This permits economical measurement designs without changing the retention law.

For uniform $X$, a balanced family has $B=Dr/d$ subsets, each announced with probability $d/(Dr)=1/B$. Write $\mathbf1[x\in S]$ for the indicator of membership, $H$ for Shannon entropy and $I$ for mutual information. Bayes' rule then gives
\begin{equation}\label{eq:announcement-information}
 \Pr(X=x\mid S)=\frac{\mathbf1[x\in S]}d,\qquad
 H(X\mid S)=\log_2d,\qquad I(X;S)=\log_2(D/d).
\end{equation}
The announcement therefore reveals $\log_2(D/d)$ bits under the stated uniform prior. Secrecy must also condition on detection, Bob's acceptance and the remaining public messages. For a symbol-dependent error distribution, the announced subset can reveal information about correctness. For example, with $D=3,d=2$ and errors occurring only when $X=0$, the announcement $\{1,2\}$ guarantees a correct round. Equation~\eqref{eq:pair-retention} still holds. It controls the average rejection of each wrong pair, not independence of correctness from the announcement.

\subsection{The retained quantum state and its phase test}
The gain and QBER determine how many symbols remain and how often Alice and Bob disagree. To bound Eve's knowledge, we also need a complementary measurement on the same state as the retained key measurement.

Use the equivalent entanglement-based, or source-replacement, description in which Alice holds one half of the maximally entangled state $\ket{\Phi_D}=D^{-1/2}\sum_x\ket{x,x}$ and sends the other half through the channel. Measuring Alice's half in the key basis prepares the same uniformly distributed symbols as the actual transmitter. To represent the classical subset choice, restrict Alice's symbol to $S$ and assign each eligible announcement probability $1/r$. Bob's acceptance restricts his outcome to the same subset. With $I_D$ denoting the identity on the $D$-dimensional space, the corresponding projectors and selection operators are
\begin{equation}\label{eq:subset-operators}
 P_S=\sum_{x\in S}\ket{x}\!\bra{x},\qquad
 A_S=\frac{P_S}{\sqrt r},\qquad
 \sum_{S\in\mathcal S_d}A_S^\dagger A_S=I_D.
\end{equation}
The last equality follows because each computational basis vector occurs in exactly $r$ subsets. Thus the $A_S$ form a valid quantum instrument: the possible subset choices together preserve total probability. Let $\rho_{ABE}$ be the normalized single-photon state after the channel, conditional on passing a basis-independent receiver filter common to the key and X-basis measurements. Here $A,B$ denote Alice's and Bob's quantum systems, $E$ is Eve's system, and $I_E$ is its identity. The finite optical theorem below specifies which detections the filter accepts. Apply Alice's selection and Bob's subset acceptance to this state. Keeping the result unnormalized retains the probability of this public branch:
\begin{equation}\label{eq:subset-instrument}
 \sigma^S_{ABE}=(A_S\otimes P_S\otimes I_E)\rho_{ABE}
 (A_S\otimes P_S\otimes I_E)^\dagger.
\end{equation}
Its trace is the probability of announcing $S$ and accepting, conditional on passing the common receiver filter; division by that trace gives the conditional state. In the implemented protocol, Alice measures her computational symbol before applying this diagonal instrument. The joint probabilities are unchanged if the instrument is applied first, so this equivalent order identifies the retained state to which the security bound applies.

The phase-error rate is the disagreement probability that would be obtained if the retained systems were measured in complementary bases instead of the key basis. It limits Eve's information even though these measurements are not performed on the secret key positions. The outcomes of the acquired X-basis rounds estimate this virtual error. To apply the uncertainty relation, the X basis must have equal overlap with every retained key symbol. Write $S=\{s_0,\ldots,s_{d-1}\}$ in public order; Fourier superpositions within this subset provide such a basis:
\begin{equation}\label{eq:subset-fourier}
 \ket{\chi_{S,k}}=\frac1{\sqrt d}\sum_{j=0}^{d-1}
       e^{2\pi\mathrm i jk/d}\ket{s_j},\qquad 0\le k<d.
\end{equation}
Alice's conjugate Fourier measurement in the source-replacement picture prepares these states at the transmitter. Bob measures in the displayed basis $\{\ket{\chi_{S,k}}\}$, so an undisturbed prepared state gives the same label. Equivalently, on $\ket{\Phi_d}$ the virtual Alice measurement uses $\ket{\chi_{S,k}^*}$ and Bob's measurement uses $\ket{\chi_{S,k}}$. Both the uniform computational ensemble on $S$ and its uniform Fourier ensemble average to $P_S/d$. Their measurement overlap is $|\langle s_j|\chi_{S,k}\rangle|^2=1/d$. Any complementary basis with this overlap gives the same argument; Section~\ref{sec:hardware-pair-tests} implements complex binary superpositions with this property.

\begin{lemma}[Matched key and X-basis states]\label{lem:matched-tests}
Suppose single-photon source ensembles conditional on the subset are identical before the key or X-basis encoding is resolved, and Bob applies a calibrated filter independent of that choice. If the accepted key effect on $S$ is $P_S$ and the accepted X-basis effect is $m_dP_S$, where $m_d$ is the known state-independent setting-match probability, then the premeasurement key and X-basis states are proportional to $\sigma^S$ and $m_d\sigma^S$, respectively. With independent fixed-probability setting choices and a key-to-X-basis probability ratio independent of $S$, their pooled retained single-photon positions form a uniform random partition conditional on the retained totals, including under a coherent attack.
\end{lemma}
\begin{proof}
The two preparations have the same average state $P_S/d$, so Eve cannot distinguish the setting from the signal ensemble conditional on $S$. Summing Bob's matching Fourier outcomes gives $m_dP_S$. Moving the common filters before the internal key or Fourier measurement therefore gives Eq.~\eqref{eq:subset-instrument} in both cases, multiplied only by the source, basis and matching probabilities. Those scalar factors do not depend on $\rho_{ABE}$.

For many rounds, apply these local maps to Eve's arbitrary joint state. Before the internal measurements, assigning a key or X-basis label to a retained position changes only its known scalar weight. All assignments with the same number of each label have the same product of weights. Conditional on those totals, each assignment is equally likely. For the balanced schedules used here, the key-to-X-basis probability ratio is also independent of $S$. Pooling the subsets therefore preserves this partition while keeping $S$ as a public label. This gives a random partition of the common retained state, without assuming independent channel errors. The finite sampling bound in Section~\ref{sec:finite-security} is applied to this partition.
\end{proof}

For the finite optical theorem, the common receiver filter accepts exactly one detected photon in the $D$ modes. A characterized mode-symmetric photon-number-resolving receiver implements this operation after a common loss channel. The photon number is counted at that receiver across all $D$ modes, with mode-independent detection inefficiency absorbed into the preceding loss. A threshold-detector realization needs an optical reduction to the same accepted-state instrument. Specifying this filter identifies the population to which the complementary measurements and the finite sampling argument refer.

For a fixed announced subset $S=s$, let $e_{{\rm ph},s}$ be the disagreement probability in the Fourier test of $\sigma^s/\Tr\sigma^s$, within that subset. The maximal squared overlap $1/d$ supplies $\log_2d$ in the uncertainty relation. The conditional von Neumann entropy $H(X\mid E,S=s,{\rm acc})$ measures Alice's private information given Eve, that subset and acceptance. Its error cost is bounded by $H_d(e)$, the entropy obtained by distributing total disagreement probability $e$ uniformly over the $d-1$ wrong labels. With binary entropy $h_2(e)=-e\log_2e-(1-e)\log_2(1-e)$, the single-photon privacy bound is
\begin{equation}\label{eq:subset-privacy}
 H(X\mid E,S=s,{\rm acc})\ge\log_2d-H_d(e_{{\rm ph},s}),\qquad
 H_d(e)=h_2(e)+e\log_2(d-1).
\end{equation}
Uniformly spreading the wrong outcomes maximizes their entropy, so the bound requires only their total probability. Since $H_d$ is maximal at $(d-1)/d$, a phase-error upper bound permitting that point must incur the full entropy cost. For an upper bound $e^U$, the safe cost is therefore
\begin{equation}\label{eq:entropy-saturation}
 H_d^{\uparrow}(e^U)=H_d\!\left(\min\{e^U,(d-1)/d\}\right).
\end{equation}
Once the error upper bound includes the maximum of $H_d$, the entropy cost equals the maximum entropy of the retained alphabet. Subset-resolved bounds can be combined with their observed weights; concavity of $H_d$ also gives a conservative aggregate bound from the weighted average phase error. Section~\ref{sec:finite-security} derives the smooth finite-string bound.

\paragraph{Why the global phase error is insufficient.}
The classical retention law counts wrong key outcomes. To see why a global Fourier error need not give the phase error within the retained subset, consider a mixture of three-dimensional maximally entangled states. Let $Q$ denote the symbol-error probability in this example. Let $a$ label a cyclic shift of Bob's symbol and $b$ label a relative phase, with addition modulo three, and put $\omega=e^{2\pi\mathrm i/3}$:
\begin{equation}
 \ket{\Phi_{ab}}=\frac1{\sqrt3}\sum_{x=0}^2\omega^{bx}\ket{x,x+a},\qquad
 \rho=\sum_{a,b=0}^2p_ap_b\proj{\Phi_{ab}},\qquad p=(1-Q,Q/2,Q/2),
\end{equation}
The global computational and conjugate-Fourier measurements both have uniform errors with total probability $Q$. To find the actual retained errors, project onto $S=\{0,1\}$ and resolve the state in the ordered Bell basis $(\Phi^+,\Phi^-,\Psi^+,\Psi^-)$, where $\ket{\Phi^\pm}=(\ket{00}\pm\ket{11})/\sqrt2$ and $\ket{\Psi^\pm}=(\ket{01}\pm\ket{10})/\sqrt2$. The $a=0$ terms retain both $\ket{00}$ and $\ket{11}$, whereas each $a\ne0$ term retains one product amplitude. In the first sector, the two nonzero phases have real part $\cos(2\pi/3)=-1/2$. The normalized Bell weights are
\begin{equation}\label{eq:qutrit-weights}
 \left(\frac{(1-Q)(4-3Q)}{2(2-Q)},\,
 \frac{3Q(1-Q)}{2(2-Q)},\,
 \frac{Q}{2(2-Q)},\,\frac{Q}{2(2-Q)}\right).
\end{equation}
Bit disagreements are the two $\Psi$ weights, and phase disagreements are the $\Phi^-$ and $\Psi^-$ weights. Their sums give
\begin{equation}
 e_Z=\frac{Q}{2-Q},\qquad e_{\rm ph}=\frac{Q(4-3Q)}{2(2-Q)}.
\end{equation}
At $Q=0.1$, the weights are $(333,27,10,10)/380$, $e_Z=1/19$ and $e_{\rm ph}=37/380$. Using $e_Z$ as the phase error would claim $1-2h_2(1/19)=0.405056$ bits per accepted pair. The exact Bell-diagonal Devetak--Winter value for this state is only $1-H(333/380,27/380,10/380,10/380)=0.285812$ bits\cite{Devetak2005}. The bound using the correctly measured internal phase error is $1-h_2(1/19)-h_2(37/380)=0.241930$ bits. Thus the classical counting identity remains exact while a phase estimate inferred from it can overstate secrecy.

\subsection{X-basis settings and a choice from one session}
In an X-basis round, Alice chooses a subset uniformly from the balanced family and prepares a uniformly chosen Fourier state within it. Bob chooses his measurement setting independently. The average transmitted state conditional on the subset is then $P_S/d$, as required by Lemma~\ref{lem:matched-tests}. These X-basis subsets are chosen before transmission; the subsets on the remaining key rounds are announced only after the key dimension has been selected.

One complete X-basis setting can measure several disjoint pairs at once. To cover every binary subset, partition all pairs into matchings, where a matching is a collection of disjoint pairs. For even $D=2m$, label the symbols by $\{\infty\}\cup\mathbb Z_{D-1}$, where $\infty$ denotes one ordinary alphabet symbol. The matching indexed by $t$ is
\begin{equation}
 \mathcal M_t=\{\{\infty,t\}\}\cup
 \{\{t+k,t-k\}:1\le k\le m-1\},\qquad t\in\mathbb Z_{D-1}.
\end{equation}
Each $\mathcal M_t$ pairs every symbol exactly once. A finite pair $\{u,v\}$ occurs at the unique midpoint $t=(u+v)/2$ in the odd-order cyclic group, so the $D-1$ matchings partition all pairs. The states $(\ket a\pm\ket b)/\sqrt2$ on the pairs of one matching form a complete orthonormal basis. Bob's uniform choice among the matchings therefore tests Alice's announced pair with probability $m_2=1/(D-1)$.

For $D=q^2$ with $q$ a prime power, the points of the affine plane $\mathbb F_q^2$, with coordinates in the finite field $\mathbb F_q$, give another useful family. Its lines have $q$ symbols; every point lies on $q+1$ lines and every distinct pair on one. The $q+1$ parallel classes each partition all symbols into disjoint lines. Combining the internal Fourier bases of the lines in a class gives one complete measurement basis. Uniform selection of a class matches a particular line with probability $1/(q+1)$.

For other $D,d$, Alice can use all $\binom Dd$ subsets. Bob chooses one subset uniformly, projects onto it and, on success, measures its Fourier basis. The matching probability is then $m_d=1/\binom Dd$. In four dimensions the pairs admit the three-setting matching construction, so $m_2=1/3$. The four triples use $m_3=1/4$, and the full alphabet has $m_4=1$. These factors multiply the actual X-basis counts.

For $D=4$, the binary settings measure the pairs $\{0,1\},\{2,3\}$; $\{0,2\},\{1,3\}$; and $\{0,3\},\{1,2\}$, respectively. Each setting measures two pairs; Bob's detector label identifies both the pair and its X-basis outcome. The three settings therefore cover all six random subsets. Section~\ref{sec:hardware-pair-tests} gives their phase settings. For a ternary candidate, the complete measurement basis consists of the three Fourier states of the chosen triple and the excluded key state. Bob retains only the triple outcomes, giving the subset acceptance required by Lemma~\ref{lem:matched-tests}.

For an adaptive session these matching factors are only one part of the X-basis allocation. Let $p_Z^A,p_Z^B$ be their key-basis probabilities. Conditional on an X-basis choice, Alice and Bob choose family $j$ independently with probabilities $\alpha_j,\beta_j$, where $\sum_j\alpha_j=\sum_j\beta_j=1$. If $m_j$ is the setting-match probability within that family, the probability of a matched X-basis round is
\begin{equation}\label{eq:family-allocation}
 \gamma_{X,j}=(1-p_Z^A)(1-p_Z^B)\alpha_j\beta_jm_j.
\end{equation}
Each candidate is secured by its own acquired X-basis counts.

The intensities, setting probabilities and candidate list are fixed before transmission. An independently labelled portion of the key-basis rounds is sacrificed: Alice and Bob reveal both symbols and discard those rounds. This sample provides key-basis gains and errors for selecting the dimension; the X-basis rounds provide the separate phase-error estimates needed for secrecy. A public rule uses that sample and the matched X-basis outcomes to choose one candidate. Alice then announces subsets only for that candidate on the remaining key rounds. Bob returns the acceptance flags, and the selected branch extracts its predeclared key length if its retained counts pass the corresponding acceptance test. Section~\ref{sec:finite-security} proves security with this complete transcript and gives an example with fixed source settings and X-basis probabilities. Optimizing the intensity separately for each candidate, as in Fig.~3 of the main text, instead compares designs for a future session.

\section{Key rates under uniform noise}\label{sec:symmetric}

The retention law explains how the observations change. A uniform-noise model lets us determine exactly when that change increases the key rate. Let $s>0$ be the detected correct-signal weight and $y\ge0$ the uniform background weight in each of the $D$ modes. The background produces a correct outcome in one mode and wrong outcomes in the other $d-1$ modes that survive second sifting. A retained alphabet of size $d$ then has gain and error
\begin{equation}\label{eq:symmetric-gain}
 Q^{(d)}=s+dy,\qquad E^{(d)}=\frac{(d-1)y}{s+dy}.
\end{equation}
The underlying detected single-photon state is proportional to $s\proj{\Phi_D}+DyI_{AB}/D^2$, where $\ket{\Phi_D}=D^{-1/2}\sum_x\ket{x,x}$ and $I_{AB}/D^2$ is the maximally mixed state of the two $D$-dimensional systems. An isotropic state is a mixture of these maximally entangled and maximally mixed components. Summed over all announced subsets, the filters retain its maximally entangled component with total weight $s$ and its uniform component with total weight $dy$. The retained state is again isotropic, so its internal phase error equals $E^{(d)}$. This state assumption supplies the phase relation used in this uniform-noise model; Section~\ref{sec:protocol} gives the measurements needed when the state is unknown.

In this isotropic state, privacy and reconciliation have the same entropy cost $H_d(E^{(d)})$, with coefficients one and $f\ge1$, respectively. Here $f$ is the error-correction inefficiency: reconciliation reveals $f$ times the Shannon entropy of the symbol errors. Multiplying the private information per accepted symbol by the retained gain gives the unclipped rate
\begin{equation}\label{eq:symmetric-rate}
 \widetilde R_d=(s+dy)\big[\log_2d-(1+f)H_d(E^{(d)})\big].
\end{equation}
The implemented rate is $[\widetilde R_d]_+=\max\{\widetilde R_d,0\}$, since Alice and Bob can abort. Dividing by $s+Dy$ gives the key per pre-sifting detection plotted in main Fig.~2, including background. This denominator is common to every retained dimension on the same channel, so it does not change which dimension gives the most key.

\subsection{Why the best dimension decreases one step at a time}
To compare dimensions on the same channel, divide out the common signal scale $s$ and put $x=y/s$, the background-to-signal ratio per physical mode. Multiplying the entropy by the gain removes its conditional normalization. In natural logarithms, write $\mathcal H(d,x)$ for this rescaled entropy and $\Phi_f(d,x)$ for the corresponding key-rate expression:
\begin{align}
 \mathcal H(d,x)&=(1+dx)\ln(1+dx)-(1+x)\ln(1+x)-(d-1)x\ln x,\\
 \Phi_f(d,x)&=(1+dx)\ln d-(1+f)\mathcal H(d,x),\qquad
 \widetilde R_d=\frac{s}{\ln2}\Phi_f(d,x).
\end{align}
We use $0\ln0=0$ at $x=0$. The allowed dimensions are integers, but extending the objective to real $d\ge1$ lets us compare their adjacent gains. Curvature in $d$ determines whether these gains shrink with dimension, and the mixed derivative determines how background changes them. For $x>0$, differentiation yields
\begin{align}\label{eq:dimension-derivatives}
 \partial_d\Phi_f&=\frac1d+x\left[\ln d-f-(1+f)\ln\frac{1+dx}{x}\right],\\
 \partial_d^2\Phi_f&=-\frac{1+fd^2x^2}{d^2(1+dx)}<0,\\
 \partial_x\partial_d\Phi_f&=1-f\ln d+(1+f)(\ln z-z)<0,
 \qquad z=\frac{dx}{1+dx}.\nonumber
\end{align}
The last sign follows from $0<z<1$ and $\ln z-z<-1$. Thus the rate is strictly concave in dimension, and the marginal benefit of increasing dimension falls as the background grows.

For neighboring integers define $\Delta_d(x)=\Phi_f(d+1,x)-\Phi_f(d,x)$. Integrating the mixed derivative in Eq.~\eqref{eq:dimension-derivatives} from $d$ to $d+1$ shows that $\Delta_d$ is strictly decreasing. At zero background,
\begin{equation}
 \Delta_d(0)=\ln\frac{d+1}{d}>0.
\end{equation}
For large $x$, $\mathcal H(d,x)=dx\ln d+O(\ln x)$, and therefore
\begin{equation}
 \Delta_d(x)=-fx\big[(d+1)\ln(d+1)-d\ln d\big]+O(\ln x)\longrightarrow-\infty.
\end{equation}
Each pair of adjacent dimensions crosses exactly once, at a background-to-signal ratio $x=\tau_d$. Strict concavity gives $\Delta_{d+1}(x)<\Delta_d(x)$, so $\tau_{d+1}<\tau_d$. As $x$ increases, the maximizing integer consequently changes from $D$ to $D-1$, then to $D-2$, and so on.

It remains to check that none of these changes occurs after the key has already vanished. The continuous extension satisfies $\Phi_f(1,x)=0$. If a strictly concave function $F$ obeys $F(1)=0$ and $F(d)=F(d+1)$, ordering its secant slopes gives
\begin{equation}
 \frac{F(d)}{d-1}>F(d+1)-F(d)=0.
\end{equation}
Every adjacent crossover is therefore at positive rate. Conversely, if $F(2)\le0$, then $F(d)/(d-1)<F(2)$ for every integer $d>2$. Once the binary strategy reaches zero, all larger strategies have already done so. Together these facts prove the full sequence of optimal dimensions, including the final transition to abort.

\subsection{The common QBER axis and the final threshold}
The figure uses the raw $D$-dimensional QBER rather than the proof variable $x$. Solving its relation to $x$ and substituting into each retained error gives
\begin{equation}\label{eq:symmetric-axis}
 E_D=\frac{(D-1)x}{1+Dx},\qquad
 x=\frac{E_D}{D-1-DE_D},\qquad
 E^{(d)}=\frac{(d-1)E_D}{D-1-(D-d)E_D}.
\end{equation}
Every candidate at a given $E_D$ refers to the same physical channel, with its own retained error fraction.

At $f=1.1$, the full $D=16$ strategy stops when $H_{16}(E)=\log_2(16)/2.1$, giving $E=27.158\%$. The final adaptive threshold is found from $H_2(E^{(2)})=1/2.1$ and then converted back to the raw 16-dimensional QBER using Eq.~\eqref{eq:symmetric-axis}. It is $63.087\%$. These are the 27.2\% and 63.1\% values in main Fig.~2. The accompanying source-data script also solves every adjacent crossing directly from $\Delta_d(x)=0$.

\subsection{What improving the detectors changes}
For a single-photon signal with $s=c\eta$, where $\eta$ is the transmission probability and $c$ is a fixed coupling factor, any particular crossover or zero-rate threshold fixes a value $x_*$. Its transmission is therefore $\eta_*=y/(cx_*)$. Reducing the background $y$ by a common factor $a$ reduces each such threshold transmission by the same factor. At fibre distance $L$, write $\eta=\eta_0 10^{-\alpha L/10}$, where $\eta_0$ is the distance-independent transmission factor and $\alpha$ is the attenuation in dB per unit length. The resulting increase in each distance is
\begin{equation}
 \Delta L=\frac{10}{\alpha}\log_{10}\frac1a.
\end{equation}
Better detectors extend the reach of every strategy in this model, while leaving their ordering on the noise-ratio axis unchanged. The weak-coherent-pulse replacement model also contains $1-Dy$ and nonlinear transmission terms, so its numerical distance comparison uses the exact gains derived in Section~\ref{sec:decoy-model}.

\section{Decoy-state rates and receiver comparisons}\label{sec:decoy-model}

To calculate the decoy-state rates, we first specify how signal and background produce the observed gains and errors. Applying the retention law then gives the data for each smaller alphabet. The vacuum and weak decoys bound its single-photon contribution, which enters the key-rate formula. Section~\ref{sec:finite-security} carries out the corresponding inference from finite counts.

Throughout this section, $D$ is the number of modes resolved by the physical receiver and $d$ is the size of the retained alphabet. When only the total error fraction $e$ is known, the largest error entropy occurs when the $d-1$ wrong labels have equal probabilities. The resulting entropy bound is
\begin{equation}
 H_d(e)=-(1-e)\log_2(1-e)-e\log_2\frac{e}{d-1}
 \label{decoy:entropy}
\end{equation}
It is increasing on $0\le e\le(d-1)/d$ and reaches $\log_2d$ at the uniform-error point.  We use $[z]_+=\max\{z,0\}$.

\subsection{Normalized replacement and pure loss}

Phase randomization turns Alice's coherent pulse into a mixture of emitted photon numbers $n=0,1,\ldots$. At mean photon number $k$, their Poisson weights are
\begin{equation}
 p_n(k)=\mathrm e^{-k}\frac{k^n}{n!}.
 \label{decoy:poisson}
\end{equation}
Let $\eta$ be the transmission of one photon and let $y$ be the replacement probability mass assigned to each of the $D$ detector outcomes.  We assume $0\le Dy<1$. Reserving weight $Dy$ for the replacement outcomes leaves the pure-loss branch weight
\begin{equation}
 \gamma_D=1-Dy.
 \label{decoy:gamma}
\end{equation}
With probability $Dy$ the channel replaces the signal by an outcome uniformly distributed over the $D$ modes.  With probability $\gamma_D$ it applies pure loss.  The asymptotic curves in main Fig.~3 count a signal detection when at least one photon survives. In the pure-loss branch this has probability
\begin{equation}
 s_n(\eta)=1-(1-\eta)^n.
 \label{decoy:pureloss}
\end{equation}
The replacement and signal branches are disjoint, with total weight $Dy+\gamma_D=1$. Their yields are therefore normalized probabilities. The finite-key forecasts in Section~\ref{finite:designs} instead count exactly one arriving photon, as required by the receiver filter specified there.

We first allow uniform optical noise with symbol-error probability $0\le e_{\rm opt}\le(D-1)/D$.  Conditional on a signal detection, the correct outcome has probability $1-e_{\rm opt}$ and each of the other $D-1$ outcomes has probability $e_{\rm opt}/(D-1)$.  A photon-number yield is the probability of a detection conditional on emitting that photon number. Before second sifting, the $n$-photon detection yield and error yield are therefore
\begin{align}
 Y_{n,D}&=\gamma_Ds_n+Dy,\nonumber\\
 T_{n,D}&=\gamma_Ds_ne_{\rm opt}+(D-1)y.
 \label{decoy:raw-yields}
\end{align}
Here and below an error yield is the joint probability of detection and disagreement. Dividing it by the detection yield gives the error fraction.

The exact retention law applies separately to every photon number.  A correct signal survives, a wrong signal survives with probability $(d-1)/(D-1)$, and a replacement outcome survives exactly when it lies in the announced subset.  The signal survival probability and its conditional error fraction are respectively
\begin{equation}
 a_{D,d}=1-\frac{D-d}{D-1}e_{\rm opt},
 \qquad
 e_{{\rm opt},D\to d}
 =\frac{(d-1)e_{\rm opt}}{D-1-(D-d)e_{\rm opt}}.
 \label{decoy:signal-erasure}
\end{equation}
The retained yields are then
\begin{align}
 Y_{n,d}
 &=Y_{n,D}-\frac{D-d}{D-1}T_{n,D}
   =a_{D,d}\gamma_Ds_n+dy,
 \nonumber\\
 T_{n,d}
 &=\frac{d-1}{D-1}T_{n,D}
   =a_{D,d}\gamma_Ds_ne_{{\rm opt},D\to d}+(d-1)y.
 \label{decoy:retained-yields}
\end{align}
Second sifting keeps only $d$ of the $D$ replacement outcomes and converts a fraction of the uniform optical noise into erasures. The signal branch still carries the factor $\gamma_D$ of the physical $D$-mode receiver. A factor $1-dy$ would describe a different physical receiver.

Poisson averaging uses $\sum_n p_n(k)(1-\eta)^n=\mathrm e^{-k\eta}$. It gives the gain and error gain at intensity $k$: 
\begin{align}
 Q_{k,d}
 &=\sum_{n\ge0}p_n(k)Y_{n,d}
   =a_{D,d}\gamma_D(1-\mathrm e^{-k\eta})+dy,
 \nonumber\\
 Q_{k,d}E_{k,d}
 &=\sum_{n\ge0}p_n(k)T_{n,d}
 \nonumber\\
 &=a_{D,d}\gamma_D(1-\mathrm e^{-k\eta})e_{{\rm opt},D\to d}
   +(d-1)y.
 \label{decoy:coherent-gains}
\end{align}
For the vacuum setting, $Y_{0,d}=dy$ and $E_{0,d}=(d-1)/d$. To specify the complementary observations in the numerical model, we assume the same retained error statistics in the key and internal complementary bases. For the single-photon signal this is realized by depolarizing noise: its source-replacement state is $v\proj{\Phi_D}+(1-v)I_{D^2}/D^2$, with visibility $v=1-De_{\rm opt}/(D-1)$. Here $v$ is the maximally entangled weight and $1-v$ the white-noise fraction. Subset filtering preserves this isotropic form, which gives equal internal bit and phase errors. Under an arbitrary attack, the matched measurements of Lemma~\ref{lem:matched-tests} supply the phase-error estimate for the filtered state.

At signal mean photon number $\mu$, the single-photon contribution to the gain would be known exactly if the channel parameters were known:
\begin{equation}
 Q_{1,d}=p_1(\mu)Y_{1,d}
 =\mu\mathrm e^{-\mu}\bigl(a_{D,d}\gamma_D\eta+dy\bigr),
 \label{decoy:exact-q1}
\end{equation}
and its honest phase-error rate would be $T_{1,d}/Y_{1,d}$. The plotted key-rate lower bound instead infers the single-photon contribution and phase error from the decoy observations, using the bounds derived below.

\subsection{Vacuum-plus-weak-decoy bounds}

Take three intensities $\mu,\nu,0$ with $0<\nu<\mu$, with identical conditional $n$-photon preparations across intensities. For a fixed retained branch, multiplying the measured gain by $\mathrm e^k$ removes the Poisson exponential and exposes the common photon-number yields:
\begin{equation}
 S_{k,d}=Q_{k,d}\mathrm e^k
 =\sum_{n\ge0}\frac{k^n}{n!}Y_{n,d}.
 \label{decoy:gain-series}
\end{equation}
To lower-bound the single-photon yield without estimating all multiphoton yields, weight the signal gain by $\nu^2/\mu^2$ so that its two-photon term cancels the weak-decoy term, and subtract the vacuum contribution. The resulting lower bound will carry a superscript $L$. The single-photon coefficient remains positive, while $\nu^n-\nu^2\mu^{n-2}<0$ for every $n\ge3$:
\begin{align}
 &S_{\nu,d}-\frac{\nu^2}{\mu^2}S_{\mu,d}
 -\left(1-\frac{\nu^2}{\mu^2}\right)Y_{0,d}
 \nonumber\\
 &\quad=\left(\nu-\frac{\nu^2}{\mu}\right)Y_{1,d}
 +\sum_{n\ge3}\frac{\nu^n-\nu^2\mu^{n-2}}{n!}Y_{n,d}
 \label{decoy:signed-combination}
\end{align}
Because every yield is non-negative, the higher-order sum is nonpositive. The measured combination is therefore at most the positive single-photon coefficient times the single-photon yield. Dividing by that coefficient gives a lower bound, with zero used whenever the result is negative:
\begin{equation}
 Y_{1,d}^{L}=
 \left[
 \frac{\mu}{\mu\nu-\nu^2}
 \left(
 Q_{\nu,d}\mathrm e^\nu
 -\frac{\nu^2}{\mu^2}Q_{\mu,d}\mathrm e^\mu
 -\frac{\mu^2-\nu^2}{\mu^2}Y_{0,d}
 \right)
 \right]_+.
 \label{decoy:y1-lower}
\end{equation}
The single-photon contribution to the signal gain is consequently
\begin{equation}
 Q_{1,d}^{L}=\mu\mathrm e^{-\mu}Y_{1,d}^{L}.
 \label{decoy:q1-lower}
\end{equation}
The three observed gains thus determine the single-photon contribution used in the key rate.

The phase-error bound is obtained from the matched X-basis rounds. Write $Q^{\rm t}_{k,d}$ and $E^{\rm t}_{k,d}$ for the matched X-basis gain and disagreement fraction at intensity $k$, and $T^{\rm t}_{k,d}=Q^{\rm t}_{k,d}E^{\rm t}_{k,d}$ for their disagreement gain. The superscript ${\rm t}$ denotes the acquired X-basis measurements. The gain is normalized to the same subset filter as the key gain: the known probabilities of selecting the X-basis family and settings and of their matching have been removed. This normalization is needed before comparing the single-photon yields in the two kinds of round. The photon-number expansion of the disagreement gain separates the single-photon contribution from non-negative vacuum and multiphoton contributions. Here $T^{\rm ph}_{n,d}$ denotes the X-basis disagreement yield; only the single-photon term is identified with the virtual retained phase-error yield by Lemma~\ref{lem:matched-tests}:
\begin{equation}
 T^{\rm t}_{\nu,d}\mathrm e^\nu
 =e_0Y^{\rm t}_{0,d}+\nu T^{\rm ph}_{1,d}
 +\sum_{n\ge2}\frac{\nu^n}{n!}T^{\rm ph}_{n,d},
 \qquad e_0=\frac{d-1}{d}.
 \label{decoy:error-series}
\end{equation}
When the asymptotic data obey the model constraints, subtracting the vacuum contribution and dropping the non-negative multiphoton terms gives an upper bound on the single-photon disagreement yield:
\begin{equation}
 T^{\rm ph,U}_{1,d}=
 \frac{T^{\rm t}_{\nu,d}\mathrm e^\nu-e_0Y^{\rm t}_{0,d}}{\nu}
 \label{decoy:t1-upper}
\end{equation}
Under the source and receiver conditions of Lemma~\ref{lem:matched-tests}, this normalization gives the same retained one-photon yield for the key and matched X-basis measurements. When $Y_{1,d}^{L}>0$, dividing the upper disagreement yield by this lower bound gives a conservative phase-error fraction:
\begin{equation}
 \widehat e_{1,d}^{U}
 =\frac{T^{\rm ph,U}_{1,d}}{Y_{1,d}^{L}}
 =\frac{\mu\bigl(T^{\rm t}_{\nu,d}\mathrm e^\nu-e_0Y^{\rm t}_{0,d}\bigr)}
 {\nu Q_{1,d}^{L}\mathrm e^\mu}
 \label{decoy:e1-upper}
\end{equation}
If the lower bound vanishes, the single-photon privacy contribution is set to zero.

The privacy cost is the largest value of $H_d$ allowed by the error upper bound. Once the bound includes the uniform-error point, that cost remains at its maximum. This gives the entropy-saturated function
\begin{equation}
 H_d^{\uparrow}(u)
 =\max_{0\le z\le\min\{u,1\}}H_d(z)
 =H_d\!\left(\min\left\{u,\frac{d-1}{d}\right\}\right),
 \qquad u\ge0.
 \label{decoy:entropy-saturation}
\end{equation}
Thus the single-photon privacy term vanishes when $\widehat e_{1,d}^{U}\ge(d-1)/d$. The capped argument selects the maximum entropy compatible with the bound; the physical error fraction may exceed this argument.

A pulse contributes to the signal-key record only if it has signal intensity and both parties choose the key setting. If $p_\mu$ is the signal-intensity probability and $p_{Z,A},p_{Z,B}$ are the key-basis probabilities, their independent choices give the acquisition probability
\begin{equation}
 q=p_\mu p_{Z,A}p_{Z,B}
 \label{decoy:acquisition-factor}
\end{equation}
A vacuum emission carries no information about Alice's symbol. Given its announced subset and acceptance, that uniformly chosen symbol remains private within the subset, contributing $\log_2d$ bits before reconciliation. Together with the single-photon term, this supplies the private contribution; reconciliation is paid on all retained signal-key detections. With this acquisition factor, the asymptotic two-decoy key-rate lower bound per emitted pulse is
\begin{align}
 R_{D\to d}^{\rm 2dec}
 =q\Bigl[&\mathrm e^{-\mu}Y_{0,d}\log_2d
 +Q_{1,d}^{L}\bigl(\log_2d-H_d^{\uparrow}(\widehat e_{1,d}^{U})\bigr)
 \nonumber\\[-1mm]
 &-fQ_{\mu,d}H_d(E_{\mu,d})\Bigr]_+ .
 \label{decoy:rate}
\end{align}
The rate per emitted pulse includes $q$, whereas the rate per signal-intensity matched-basis trial is $R_{D\to d}^{\rm 2dec}/q$.  X-basis setting probabilities do not appear in the asymptotic conditional yields, but they determine how much acquisition is left for $q$ and are charged explicitly in the finite analysis.

\subsection{Pointwise design optimization}

The distance plots convert transmission to reference fibre distance using
\begin{equation}
 \eta(L)=10^{-\alpha L/10}
 \label{decoy:attenuation}
\end{equation}
with attenuation $\alpha$ in dB per unit length.  At each $L$ and for each retained dimension, the source intensity is chosen from a common domain
\begin{equation}
 \mathcal M=[\mu_{\min},\mu_{\max}],
 \qquad \nu<\mu_{\min}<\mu_{\max}\le1.
 \label{decoy:intensity-domain}
\end{equation}
The asymptotic calculations use $\mu_{\min}=0.100001$ and $\mu_{\max}=1$. A 31-point grid locates the largest sampled rate, followed by bounded refinement between its neighboring grid points with intensity tolerance $10^{-12}$. The source tables record the resulting intensity at each quoted point.

For a prospective acquisition, optimize the source intensity separately for each retained dimension, then compare those designs. This gives
\begin{equation}
 R_{D\to d}^{\rm design}(L)
 =\max_{\mu\in\mathcal M}R_{D\to d}^{\rm 2dec}(L,\mu),
 \qquad
 R_D^{\rm design}(L)=\max_{2\le d\le D}R_{D\to d}^{\rm design}(L).
 \label{decoy:design-envelope}
\end{equation}
Each $(L,d)$ curve describes a separately designed acquisition, with both $d$ and $\mu$ chosen before transmission.

For one acquisition made at a fixed signal intensity $\mu_0$, the post-acquisition envelope is instead
\begin{equation}
 R_D^{\rm common}(L;\mu_0)
 =\max_{d\in\mathcal D}R_{D\to d}^{\rm 2dec}(L,\mu_0),
 \label{decoy:common-envelope}
\end{equation}
where the finite candidate set $\mathcal D$, all matched X-basis measurements, and their selection rule were declared before transmission.  Every candidate then uses the same emitted intensity distribution and the same acquisition probabilities.  Figure~3 uses Eq.~\eqref{decoy:design-envelope}; Section~\ref{finite:common-example} gives a finite example with one common acquisition and an explicit public selection rule.

\subsection{Which receiver is being compared?}

Three constructions can share the retained alphabet size $d$ while using different physical resources.

First, a $D$-mode receiver may perform second sifting after the measurement.  Second, Alice and Bob may precommit to one $d$-element subset while retaining the same $D$-mode receiver and rejecting outcomes outside that subset.  In the uniform-noise channel above, every subset has the same statistics.  Conditioning the first construction on its announced subset gives exactly the signal and replacement terms in Eq.~\eqref{decoy:retained-yields}; the precommitted construction gives the same terms directly.  Their gains, error gains, and key-rate expressions before the common acquisition factor therefore coincide.  Second sifting makes that subset dimension available after measurement, once the observed noise is known.

Third, a receiver physically built for $d$ modes has replacement factor
\begin{equation}
 \gamma_d=1-dy,
 \label{decoy:native-gamma}
\end{equation}
rather than $\gamma_D=1-Dy$.  At zero optical error, it has the same accepted replacement background $dy$ as the $D\to d$ branch but a larger signal factor when $D>d$.  The following proposition shows that the standard two-decoy key-rate bound respects this physical ordering.

\begin{proposition}[Native-receiver ordering at zero optical error]\label{decoy:prop-native}
Fix $d$, $\eta$, $0<\nu<\mu\le1$, $y$, and $f\ge1$.  Suppose the normalized replacement model has zero optical signal error and the native and $D$-mode receivers have the same transmission, acquisition probability $q$ and replacement probability $y$ per resolved outcome.  For $D\ge d$,
\begin{equation}
 R_{D\to d}^{\rm 2dec}(\eta,\mu)
 \le R_{d\to d}^{\rm 2dec}(\eta,\mu).
 \label{decoy:native-order}
\end{equation}
The inequality is strict whenever $D>d$, $y>0$ and the $D\to d$ key-rate bound is positive. At $y=0$ the rates are equal.  It remains valid after both sides are maximized over the same intensity domain.
\end{proposition}

\begin{proof}
For $y=0$, $\gamma_D=\gamma_d=1$ and the rates coincide. We may therefore take $y>0$. At zero optical error, write $\gamma$ for the nonreplacement factor and suppress the common acquisition factor $q$.  To isolate the physical-dimension dependence, separate the single-photon estimator into a term proportional to $\gamma$ and a fixed background term. Substituting Eq.~\eqref{decoy:coherent-gains} into Eq.~\eqref{decoy:y1-lower} gives
\begin{align}
 Y_{1,d}^{L}(\gamma)&=\gamma A(\eta)+dby,
 \nonumber\\
 A(\eta)&=\frac{\mu}{\nu(\mu-\nu)}
 \left[\mathrm e^\nu(1-\mathrm e^{-\nu\eta})
 -\frac{\nu^2}{\mu^2}\mathrm e^\mu(1-\mathrm e^{-\mu\eta})\right],
 \nonumber\\
 b&=\frac{\mu}{\nu(\mu-\nu)}
 \left[\mathrm e^\nu-1
 -\frac{\nu^2}{\mu^2}(\mathrm e^\mu-1)\right].
 \label{decoy:ab-coefficients}
\end{align}
Here $A(\eta)\ge0$: for $\eta\ge0$, $(1-\mathrm e^{-t\eta})/t$ is nonincreasing in $t$, whereas $t\mathrm e^{-t}$ increases on $0<t\le1$. The bracket in $A$ is therefore at least $(1-\mathrm e^{-\nu\eta})(\mathrm e^\nu-(\nu/\mu)\mathrm e^\mu)\ge0$. Also, $(\mathrm e^t-1)/t^2$ decreases on this interval, giving $b>0$. Thus $\gamma A(\eta)+dby\ge0$, and the positive-part clipping in Eq.~\eqref{decoy:y1-lower} is inactive here.

The X-basis error contains only replacement events.  Equation~\eqref{decoy:t1-upper} becomes
\begin{equation}
 T_{1,d}^{\rm ph,U}=(d-1)cy,
 \qquad c=\frac{\mathrm e^\nu-1}{\nu}.
 \label{decoy:c-coefficient}
\end{equation}
In the series for $b$, the linear term gives one, the quadratic term cancels, and every higher-order term is negative because $\nu<\mu$. Thus $b<1$. Also $c>1$ because $\mathrm e^\nu>1+\nu$. Put $k=(d-1)cy$. For an estimated single-photon yield $u$, the phase bound $k/u$ gives a positive single-photon privacy contribution only when it lies below $(d-1)/d$, or $u>dcy$. Multiplying the saturated privacy term by $u$ and expressing it in nats gives
\begin{equation}
 P_d(u)=
 \begin{cases}
 0,&u\le dcy,\\
 u\ln d-u\ln u+(u-k)\ln(u-k)+k\ln(cy),&u>dcy.
 \end{cases}
 \label{decoy:privacy-numerator}
\end{equation}
To check convexity across both branches, note that $P_d$ and its first derivative vanish at their joining point. Above it, the second derivative is
\begin{equation}
 P_d''(u)=\frac{k}{u(u-k)}>0,
 \label{decoy:privacy-convex}
\end{equation}
so $P_d(Y_{1,d}^{L}(\gamma))$ is convex in $\gamma$.

Reconciliation depends on the full retained distribution. Put $s_\mu(\gamma)=\gamma(1-\mathrm e^{-\mu\eta})$; multiplying its conditional entropy by the gain gives the entropy numerator
\begin{equation}
 \mathcal H_d(s,y)
 =(s+dy)\ln(s+dy)-(s+y)\ln(s+y)-(d-1)y\ln y.
 \label{decoy:entropy-numerator}
\end{equation}
Direct differentiation gives $\partial_s^2\mathcal H_d<0$.  Hence $-f\mathcal H_d(s_\mu(\gamma),y)$ is convex in $\gamma$.  Apart from the positive scale factors $\mu\mathrm e^{-\mu}$ and $1/\ln2$, the remaining vacuum term is constant.  Denote this unclipped rate by $F(\gamma)$. It is therefore convex in the nonreplacement probability $\gamma$.

At $\gamma=0$, the outcome is entirely uniform replacement. Its negative unclipped rate supplies the endpoint for the convexity comparison:
\begin{equation}
 F(0)=(\mathrm e^{-\mu}-f)dy\log_2d<0.
 \label{decoy:f-zero}
\end{equation}
For $D>d$, $0<\gamma_D<\gamma_d$.  Write $\gamma_D$ as the convex combination of $0$ and $\gamma_d$ with weight $\gamma_D/\gamma_d$. Convexity then bounds its unclipped rate by the chord joining these endpoints:
\begin{equation}
 F(\gamma_D)
 \le\frac{\gamma_D}{\gamma_d}F(\gamma_d)
 +\left(1-\frac{\gamma_D}{\gamma_d}\right)F(0).
 \label{decoy:convex-chord}
\end{equation}
If $F(\gamma_D)\le0$, the positive-part inequality is immediate.  If it is positive, Eq.~\eqref{decoy:convex-chord} and $F(0)<0$ imply $F(\gamma_d)>F(\gamma_D)$.  The statement holds pointwise in $\mu$ and therefore survives maximization over a common domain.
\end{proof}

With nonzero uniform optical noise, Eq.~\eqref{decoy:signal-erasure} reduces the accepted signal error of a $D\to d$ branch, while a native $d$-mode receiver with the same total optical error has no larger alphabet from which to erase wrong outcomes.  This mechanism can reverse the zero-error ordering in the honest model, but only when the matched X-basis measurements certify the corresponding internal phase error.  Different coupling efficiencies, nonuniform noise, detector saturation, or optical background suppression define different receiver comparisons and must be modelled separately.

\section{Composable finite-key security}\label{sec:finite-security}

A finite session supplies integer counts from which Alice and Bob must determine a secure key length. Composable security bounds the distance between the actual output and an ideal uniformly random shared key independent of Eve, including the public transcript and the possibility of abort. Random intensity labels first bound the photon-number contributions. A second step identifies the signal-intensity events used for the key, and matched X-basis measurements bound their phase errors. An uncertainty relation converts these bounds into private entropy; reconciliation, verification and privacy amplification then give the secret length. This length must hold for every transcript in the predeclared acceptance region. We derive it for one candidate before showing how a common acquisition can support a public choice among several candidates.

The proof permits Eve to attack all pulses jointly. Its randomness comes from Alice's independent source labels and the predeclared key and X-basis choices. Lemma~\ref{lem:matched-tests} identifies the same retained state for key and X-basis use, which allows the observed X-basis disagreements to bound the unmeasured key phase errors.

\subsection{Source, receiver and public transcript}

Alice sends exactly $N$ phase-randomized weak coherent pulses. For a fixed candidate, we group matched key-basis rounds into $b=Z$ and X-basis rounds into $b=X$; these groups are called basis strata. Counts in the X-basis group include only rounds with matching family and subset settings and an accepted outcome. Before detection and subset acceptance, Alice chooses intensity $k\in\{\mu,\nu,0\}$ independently with known probability $p_{k|b}>0$ conditional on her basis choice $b\in\{Z,X\}$, where $\mu$ is the signal mean photon number and $0<\nu<\mu$ is the weak-decoy mean photon number. The setting $k=0$ is the vacuum decoy. The Poisson weight of photon number $n$ is $P_k(n)=e^{-k}k^n/n!$. Conditional on photon number, encoding and basis, all emitted degrees of freedom accessible to Eve are independent of the intensity choice. This condition permits decoy inference even when Eve correlates her operations across the block. The basis, intensity and X-basis setting distributions, including every setting needed by a candidate strategy, are fixed before acquisition.

Bob uses a calibrated, basis-independent, mode-symmetric front end that accepts exactly one detected photon in the $D$ modes before the internal key or X-basis measurement. A characterized photon-number-resolving receiver can implement this instrument. The same front end acts in the key and matched X-basis rounds. A threshold-detector implementation is covered when an equivalent accepted-state reduction is established. Bob fixes each outcome before basis, intensity, subset or parameter-estimation announcements. The subset instrument of Eq.~\eqref{eq:subset-instrument} then describes the retained single-photon state in both kinds of round. The classical communication is authenticated.

For a fixed strategy, $t$ contains the announced settings and intensities, its public subsets and acceptance flags, its retained key-basis counts, and the matched X-basis data. Any sacrificed symbols and other X-basis data announced in the same campaign also belong to $t$. A candidate specifies in advance an acceptance region $\mathcal Q_d$, a maximum error-correction leakage $\lambda_{{\rm EC},d}$ and an accepted output length $\ell_d$. The region $\mathcal Q_d$ is the set of public estimation records on which the candidate may return a key; records outside it cause abort. The leakage cap bounds the number of bits revealed during reconciliation. In a common campaign, only the selected strategy's subsets and counts are announced on the remaining key positions. Section~\ref{finite:menu} gives the selection rule and its complete transcript; it does not require public retained counts for competing strategies on these positions.

The estimation proceeds from observed counts to unobserved photon-number counts, and finally to the private entropy of the signal key. The notation distinguishes these stages:
\begin{center}
\begin{tabular}{p{.24\linewidth}p{.68\linewidth}}
\hline
Quantity & Meaning after second sifting\\
\hline
$c_{b,k}$ & Observed retained count in basis stratum $b$ at intensity $k$.\\
$\Lambda_{b,k}$ & Its mean over the randomized intensity labels.\\
$s_{b,n}$ & Retained $n$-photon count pooled over all intensities.\\
$M_n^{(d)}$, $n=0,1$ & Retained vacuum or single-photon count in the signal-intensity key.\\
$m_{1,d}$, $v_{1,d}$ & Single-photon matched X-basis count and its disagreements.\\
$e_1^{(d)U}(t)$ & Phase-error estimate used in the entropy bound, capped as in Section~\ref{finite:phase}.\\
$\mathcal H_d(t)$ & Certified private entropy before reconciliation.\\
$\lambda_{{\rm EC},d}$, $\ell_d$ & Reconciliation leakage cap and accepted key length.\\
\hline
\end{tabular}
\end{center}
Superscripts $L$ and $U$ denote certified lower and upper bounds. In particular, $M_0^{(d)L}(t)$ and $M_1^{(d)L}(t)$ are the counts used in Theorem~1 of Methods. Multiphoton key symbols receive no private contribution. The matched X-basis measurements estimate disagreements in virtual complementary measurements on the retained single-photon key positions.

\subsection{Finite two-decoy count bounds}\label{finite:counts}

For a fixed strategy $D\to d$, let $s_{b,n}$ be the unobserved number of retained $n$-photon emissions pooled over the three intensities in stratum $b$. In an X-basis stratum, retained includes the subset match and Bob's accepted outcome. To infer these counts, we need the probability of emitting $n$ photons and, conditional on $n$, the probability of each intensity label. Bayes' rule gives
\begin{equation}\label{finite:prior}
\tau_{n|b}=\sum_{k\in\{\mu,\nu,0\}}p_{k|b}e^{-k}\frac{k^n}{n!},
\qquad
\pi_{k|n,b}=\frac{p_{k|b}e^{-k}k^n}{n!\tau_{n|b}}.
\end{equation}
Condition on the complete photon-number pattern, encoded states and quantum record before intensity disclosure. Even under Eve's coherent attack, this fixes each retained event and its photon number while leaving its intensity label an independent categorical choice with probabilities $\pi_{k|n,b}$. If $c_{b,k}$ is the observed retained count with label $k$, its conditional mean is
\begin{equation}\label{finite:label-mean}
\Lambda_{b,k}=\sum_{n\ge0}\pi_{k|n,b}s_{b,n}.
\end{equation}
The same construction applies to the indicator that a matched X-basis outcome disagrees with its predicted internal complementary outcome. Thus decoy estimation is a statement about randomly assigned intensity labels on an otherwise fixed retained record; it does not require independent errors on different pulses.

The conditional count confidence limits follow from random intensity labelling\cite{Wiesemann2026}. For observed integer $c$, let $\Lambda$ be its unknown conditional mean. Assign a failure probability $0<\delta<1$ to each one-sided confidence limit, and define $L_\delta(c)$ and $U_\delta(c)$ as the lower and upper nonnegative solutions of
\begin{equation}\label{finite:chernoff-inverse}
c\ln(c/\Lambda)-c+\Lambda=\ln(1/\delta).
\end{equation}
At $c=0$, the lower limit is zero and the upper limit is $\ln(1/\delta)$. The conditional Poisson-binomial Chernoff bound places the mean between these limits except with probability at most $2\delta$ when both tails are used, or at most $\delta$ for either specified tail. The plotted finite designs evaluate these inverse limits numerically. A conservative closed-form alternative is
\begin{align}\label{finite:mean-bounds}
\Lambda^-_{b,k}&=\max\{0,c_{b,k}-\sqrt{2c_{b,k}L}\},\\
\Lambda^+_{b,k}&=c_{b,k}+L+\sqrt{2c_{b,k}L+L^2},
\qquad L=\ln(1/\delta).
\end{align}
Each side receives its own failure allocation. The closed-form lower limit lies at or below the corresponding inverse limit and the upper limit lies at or above it, so either pair gives valid confidence bounds. To separate the photon-number contributions, remove the known intensity probability and Poisson prefactor. Write $u_{b,k}=e^k\Lambda_{b,k}/p_{k|b}$ and $u^\pm_{b,k}=e^k\Lambda^\pm_{b,k}/p_{k|b}$. Equations~\eqref{finite:prior} and \eqref{finite:label-mean} then give
\begin{equation}\label{finite:count-expansion}
u_{b,k}=\sum_{n\ge0}\frac{k^n}{n!\tau_{n|b}}s_{b,n}.
\end{equation}
The vacuum setting isolates $n=0$. Conservative integer bounds on the pooled vacuum count are
\begin{equation}\label{finite:vacuum-count}
s_{b,0}^{L}=\max\{0,\lfloor\tau_{0|b}u^-_{b,0}\rfloor\},
\qquad
s_{b,0}^{U}=\lceil\tau_{0|b}u^+_{b,0}\rceil.
\end{equation}

For one photon, form
$u_{b,\nu}-(\nu^2/\mu^2)u_{b,\mu}-(1-\nu^2/\mu^2)u_{b,0}$.
The vacuum and two-photon coefficients cancel. The one-photon coefficient is
$(\nu-\nu^2/\mu)/\tau_{1|b}>0$, while every coefficient for $n\ge3$ is
$(\nu^n-\nu^2\mu^{n-2})/(n!\tau_{n|b})\le0$. The combination is therefore at most the one-photon contribution. Replacing the weak-decoy count by its lower limit and the subtracted signal and vacuum counts by their upper limits can only decrease it. Dividing by the positive one-photon coefficient and rounding down gives
\begin{equation}\label{finite:single-count}
s_{b,1}^{L}=
\left[
\left\lfloor
\frac{\tau_{1|b}\mu}{\mu\nu-\nu^2}
\left(
u^-_{b,\nu}-\frac{\nu^2}{\mu^2}u^+_{b,\mu}
-\left(1-\frac{\nu^2}{\mu^2}\right)u^+_{b,0}
\right)
\right\rfloor
\right]_+ ,
\end{equation}
where $[a]_+=\max\{a,0\}$. The sign of the higher-photon coefficients makes this a bound for any nonnegative sequence $s_{b,n}$.

Let $c^{\rm err}_{X,k}$ be the observed matched X-basis disagreements. Apply the same conditional-label bounds to these counts and put
$w^\pm_{X,k}=e^k\Lambda^{{\rm err},\pm}_{X,k}/p_{k|X}$.
The weak-decoy error expansion minus its vacuum term contains a nonnegative term for every $n\ge1$. Therefore the number $v_{1,d}$ of single-photon matched X-basis disagreements and the matched X-basis single-photon count $m_{1,d}$ obey, on the joint good-count event,
\begin{equation}\label{finite:test-counts}
v_{1,d}\le v_{1,d}^{U}
=\left[\left\lceil
\frac{\tau_{1|X}}{\nu}
(w^+_{X,\nu}-w^-_{X,0})
\right\rceil\right]_+ ,
\qquad
m_{1,d}\ge m_{1,d}^{L}=s_{X,1}^{L}.
\end{equation}
The X-basis counts include the actual basis, subset and setting-matching probabilities. In particular the $4\to2$ and $4\to3$ matched X-basis measurements pay their respective $1/3$ and $1/4$ matching probabilities. 

The pooled $Z$-basis counts include all three intensities, whereas only signal-intensity events enter the key. We therefore need a lower bound on the signal part of each photon-number count. Conditional on a retained $n$-photon $Z$ event, the probability of its signal label is
\begin{equation}\label{finite:signal-thinning}
\theta_n=\pi_{\mu|n,Z}
=\frac{p_{\mu|Z}e^{-\mu}\mu^n}{n!\tau_{n|Z}}.
\end{equation}
Independent label assignment now gives a binomial lower tail for the number of signal-labelled events. For $n=0,1$ we may take
\begin{equation}\label{finite:signal-counts}
M_n^{(d)L}(t)=
\left[
\left\lfloor
\theta_n s_{Z,n}^{L}
-\sqrt{2\theta_n s_{Z,n}^{L}\ln(1/\delta)}
\right\rfloor
\right]_+ .
\end{equation}
An exact lower binomial quantile may be substituted. The positive-part expression is nondecreasing in the valid pooled lower count, so using $s_{Z,n}^{L}$ remains conservative. 

The count bounds must hold together. Assigning $\delta$ to each one-sided limit gives the following budget for one candidate:
\begin{center}
\begin{tabular}{lc}
\hline
Bounds & Allocated failure probability\\
\hline
Three key-gain counts, two tails each & $6\delta$\\
Three matched X-basis gain counts, two tails each & $6\delta$\\
Weak-decoy error upper limit and vacuum error lower limit & $2\delta$\\
Signal-label thinning for vacuum and one photon & $2\delta$\\
Unused reserve & $2\delta$\\
\hline
Total & $18\delta$\\
\hline
\end{tabular}
\end{center}
The probability $\varepsilon_{\rm PE}$ that any count bound fails is therefore at most $18\delta$ by the union bound, whether or not the estimates are independent. In the common-campaign comparison below, each fixed-strategy protocol uses its actual acquisition probabilities, and only the selected strategy's retained key counts are announced. The observed randomized-label counts give the adversarial guarantees; the honest-channel model sets the acceptance region as described in Section~\ref{finite:designs}.

\subsection{Phase sampling from the matched X-basis measurements}\label{finite:phase}

The matched X-basis lemma identifies a common retained single-photon state before the internal $Z$ or Fourier measurement. Its key and X-basis maps differ by known sampling factors independent of that state. Conditional on their numbers, the positions assigned to signal-key and matched X-basis use therefore form a uniform random partition of the retained single-photon population, even for a coherent attack. This uniform partition permits random-sampling bounds even when the phase errors are correlated.

Let $n'$ be the actual number of retained signal-key single-photon positions, $m'$ the actual number of matched X-basis single-photon positions, and $v'$ the X-basis disagreements. First suppose these counts are known and both sizes are positive. The observed X-basis error fraction is $v'/m'$. Serfling's inequality\cite{Serfling1974} bounds how much the unmeasured key fraction can exceed it: except with probability $\varepsilon_{\rm samp}$, the excess is at most a radius whose square is
\begin{equation}\label{finite:serfling-radius}
\frac{\ln(1/\varepsilon_{\rm samp})(n'+m')(n'+1)}
{2m'n'^2}.
\end{equation}
The displayed bound uses Serfling's lower tail for the X-basis sample. Its upper tail for the key sample bounds the same excess with $m'$ and $n'$ exchanged in the radius. We choose the smaller radius using only the sample sizes, so this choice retains the same failure probability. Factoring out $(1/m'+1/n')$ leaves the smaller of $1+1/n'$ and $1+1/m'$.

In the actual protocol, photon-number counts are bounded rather than observed. On the good-count event, let $n=M_1^{(d)L}(t)\le n'$, $m=m_{1,d}^{L}(t)\le m'$ and $v=v_{1,d}^{U}(t)\ge v'$. The X-basis error fraction satisfies $v'/m'\le v/m$, and the radius increases when either sample size decreases. Substituting the certified bounds therefore gives the usable phase-error estimate
\begin{equation}\label{finite:phase-raw}
\widehat e_1^{(d)U}(t)=\frac vm+
\sqrt{\frac{\ln(1/\varepsilon_{\rm samp})}{2}
\left(\frac1m+\frac1n\right)
\min\left\{1+\frac1n,1+\frac1m\right\}} .
\end{equation}
It bounds the physical phase-error fraction except on the count or sampling failure events. If $n=0$ or $m=0$, we assign no positive single-photon privacy contribution and do not evaluate this expression.

The phase estimate now has to be converted into an entropy bound. The $d$-ary entropy increases only until $(d-1)/d$, where it reaches $\log_2d$. A larger error upper bound must not lower the entropy cost. We therefore use the saturated continuation
\begin{equation}\label{finite:entropy}
H_d^\uparrow(e)=
\begin{cases}
-e\log_2[e/(d-1)]-(1-e)\log_2(1-e),
&0\le e\le(d-1)/d,\\
\log_2d,&e>(d-1)/d,
\end{cases}
\end{equation}
and set
\begin{equation}\label{finite:phase-entropy}
e_1^{(d)U}(t)=
\min\{(d-1)/d,\widehat e_1^{(d)U}(t)\}.
\end{equation}
The cap selects the entropy cost; the physical phase-error fraction may exceed $(d-1)/d$. At the cap, the single-photon entropy cost equals the retained alphabet entropy, so its bracket in the key formula below is zero.

The phase bound enters the uncertainty relation through the number of complementary strings that could agree with the X-basis data. This count limits Bob's uncertainty about Alice's complementary outcomes and hence the entropy that must be subtracted from the key. An exact count of compatible strings can replace the entropy approximation in Eq.~\eqref{finite:entropy}. Among $n'$ retained single-photon positions, at most $k$ phase disagreements leave
\begin{equation}\label{finite:hamming-volume}
V_d(n',k)=\sum_{j=0}^{k}\binom{n'}j(d-1)^j
\end{equation}
Fourier strings compatible with Bob's record. Hence their conditional max entropy is at most $\log_2V_d(n',k)\le n'H_d^\uparrow(k/n')$. Let $K$ be the total number of disagreements in the virtual population of $n'+m'$ positions. The probability $F_K(v')$ of observing at most $v'$ disagreements in the X-basis sample is the hypergeometric tail
\begin{equation}\label{finite:hypergeom}
F_K(v')=\sum_{j=0}^{v'}
\frac{\binom Kj\binom{n'+m'-K}{m'-j}}
{\binom{n'+m'}{m'}} .
\end{equation}
Impossible binomial terms are zero. For each observed $v'$, a one-sided upper confidence limit is the largest $K$ for which $F_K(v')>\varepsilon_{\rm samp}$, and at most $\min\{n',K-v'\}$ of those disagreements can lie in the key positions. If uncertain counts are used with this exact alternative, the privacy expression must be minimized jointly over feasible $(n',m',v')$; separate substitution of the three bounds need not preserve monotonicity. The finite designs below use Eqs.~\eqref{finite:phase-raw}--\eqref{finite:phase-entropy}.

\subsection{Fixed accepted length and security proof}\label{finite:theorem-section}

The private entropy has two contributions. Vacuum-origin key symbols are uniform within the announced subset and unknown to Eve; single-photon symbols contribute $\log_2d$ bits minus the uncertainty inferred from the matched X-basis rounds. Assigning no private contribution to multiphoton emissions gives
\begin{equation}\label{finite:privacy}
\mathcal H_d(t)=
M_0^{(d)L}(t)\log_2d+
M_1^{(d)L}(t)
\left[\log_2d-H_d^\uparrow\!\left(e_1^{(d)U}(t)\right)\right].
\end{equation}
This is the entropy available before reconciliation and the finite security costs below.

Fix the accepted output length, acceptance region $\mathcal Q_d$, error-correction cap $\lambda_{{\rm EC},d}$, verification-tag length and independent public seed procedures before acquisition. The verification and privacy-amplification seeds can be drawn after the transcript is known; neither depends on the secret symbols. Error correction either stays within the cap or aborts. In addition to this leakage, the key length pays for entropy smoothing, the verification tag, two public decision bits and privacy amplification. Here $\varepsilon_{\rm ch}$ is the smoothing parameter used in combining entropy bounds, $\varepsilon_{\rm PA}$ is the privacy-amplification error, and $\varepsilon_{\rm cor}$ is the probability bound for returning unequal keys. Denote the verification-tag length by $t_{\rm ver}$ and the total finite entropy cost by $\Delta$. Then
\begin{equation}\label{finite:overhead}
t_{\rm ver}=\left\lceil\log_2\frac1{\varepsilon_{\rm cor}}\right\rceil,
\qquad
\Delta=
\left\lceil\log_2\frac2{\varepsilon_{\rm ch}^2}\right\rceil
+t_{\rm ver}+2+
\left\lceil2\log_2\frac1{\varepsilon_{\rm PA}}\right\rceil .
\end{equation}
Let $\varepsilon_{\rm auth}$ bound authentication failure. The two extra bits in $\Delta$ conservatively charge the public verification result and the final decision flag. Other secret-dependent messages must be charged as well; the public subset, settings and decoy labels already enter the conditional security state.

\begin{theorem}[Finite key for a predeclared strategy]\label{finite:theorem}
Under the source, receiver, matched X-basis and authenticated-communication conditions above, fix $\mathcal Q_d$, $\lambda_{{\rm EC},d}$ and $\ell_d$ before sending the $N$ pulses. Suppose the probability that any count bound fails is at most $\varepsilon_{\rm PE}$ and phase sampling fails with probability at most $\varepsilon_{\rm samp}$. If every accepted transcript obeys
\begin{equation}\label{finite:length}
0\le\ell_d\le
\left\lfloor
\inf_{t\in\mathcal Q_d}\mathcal H_d(t)
-\lambda_{{\rm EC},d}-\Delta
\right\rfloor ,
\end{equation}
then the returned fixed-length key is composably secure against coherent attacks. Removing the count and sampling failure events costs their square root in purified distance; entropy smoothing, privacy amplification, verification and authentication contribute their respective errors. The resulting composable security error $\varepsilon_d$ satisfies
\begin{equation}\label{finite:security-error}
\varepsilon_d\le
2\sqrt{\varepsilon_{\rm PE}+\varepsilon_{\rm samp}}
+2\varepsilon_{\rm ch}+\varepsilon_{\rm PA}
+\varepsilon_{\rm cor}+\varepsilon_{\rm auth}.
\end{equation}
If the right side of Eq.~\eqref{finite:length} is negative, the candidate has no accepted positive key. The ideal functionality carries the same public transcript, abort flag and accepted key length; the error in Eq.~\eqref{finite:security-error} is acceptance-weighted and is not divided by the probability of acceptance.
\end{theorem}

\begin{proof}
Virtually reveal the photon-number pattern and all multiphoton key symbols to Eve. This can only weaken the key. For the complete public transcript, the randomized-label argument of Section~\ref{finite:counts} supplies vacuum and single-photon lower counts outside an event whose total probability is at most $\varepsilon_{\rm PE}$; on that good event all vacuum and single-photon count bounds used below hold. Lemma~\ref{lem:matched-tests} supplies the common completely positive filter, so the sampling bound of Section~\ref{finite:phase} applies to a virtual complementary measurement of the remaining single-photon systems.

For fixed photon numbers and public X-basis data, consider the projector onto pairs of virtual complementary strings whose key disagreement count satisfies that sampling bound. Its rejected weight in the joint state before acceptance is the probability that the virtual measurement would violate the bound, at most $\varepsilon_{\rm samp}$ after averaging over the random partition. The count-good event is stored in classical registers. Applying the corresponding phase projector within each allowed classical block therefore defines a joint good projector, with total rejected weight at most $\varepsilon_{\rm PE}+\varepsilon_{\rm samp}$. This construction acts on the joint state of all retained systems and permits coherent correlations between them.

Before restricting to accepted transcripts, project the normalized joint state onto the combined good event and normalize this good-event state. Its purified distance from the original state is at most $\sqrt{\varepsilon_{\rm PE}+\varepsilon_{\rm samp}}$. Restriction to $\mathcal Q_d$ is then applied to both states as a trace-nonincreasing map, so a low acceptance probability cannot amplify this unconditional distance. Returning to the original state's public-transcript and Eve marginal in the ideal key comparison contributes the leading factor two in Eq.~\eqref{finite:security-error}\cite{Wiesemann2026}. The normalization occurs before acceptance, not separately within each accepted transcript.

Within each photon-number and transcript stratum satisfying these bounds, the internal key and complementary bases have maximal squared overlap $1/d$. Let $n_1$ be its actual number of retained signal-key single-photon symbols, let $Z_1$ be their key-basis string, and let $X_1$ be the virtual string obtained by measuring these same systems in the complementary basis. Let $C$ contain the complete estimation transcript $t$, including the public source, subset and X-basis data, and let $B$ denote Bob's complementary information. The conditional min-entropy $H_{\min}$ quantifies the private randomness in $Z_1$ against Eve's system $E$; the conditional max-entropy $H_{\max}$ quantifies Bob's uncertainty about $X_1$. The entropic uncertainty relation connects them through the overlap $1/d$\cite{TomamichelRenner2011}:
\begin{equation}\label{finite:uncertainty}
H_{\min}(Z_1|E,C)
\ge n_1\log_2d-H_{\max}(X_1|B,C),
\end{equation}
The phase-string count in Eq.~\eqref{finite:hamming-volume} bounds the second term by $n_1H_d^\uparrow(e_1^{(d)U})$. Because the resulting single-photon bracket is nonnegative, the certified lower count $M_1^{(d)L}$ may replace $n_1$.

A vacuum emission carries no symbol-dependent system to Eve. Conditional on its public subset, Alice's symbol is uniform among its $d$ members, and Bob's basis-independent acceptance does not depend on which member Alice chose. This uniformity also holds given the other key symbols and the complete estimation transcript: neither the transmitted vacuum nor the retained detection counts reveal the chosen member of the subset. The count-good restriction uses photon numbers and counts, and the phase projector acts only on single-photon systems, so both preserve this vacuum randomness. If $Z_0$ is the vacuum-origin key string and $n_0$ its actual length, its conditional min-entropy given $Z_1$, Eve and the public data is therefore $n_0\log_2d$. Combining this term with the bound on $H_{\min}(Z_1|E,C)$ through the smooth-entropy chain rule, and replacing $n_0$ by its lower bound, gives
\begin{equation}\label{finite:combined-min-entropy}
H_{\min}^{\varepsilon_{\rm ch}}(Z_0Z_1|E,C)_{\rm good}
\ge\mathcal H_d(t)
-\left\lceil\log_2\frac2{\varepsilon_{\rm ch}^2}\right\rceil .
\end{equation}
The chain-rule parameter $\varepsilon_{\rm ch}$ controls smoothing within the good-event state and incurs the displayed entropy penalty. Restoring the excluded count and phase failures contributes the leading distance term in Eq.~\eqref{finite:security-error}, while chain-rule smoothing contributes $2\varepsilon_{\rm ch}$\cite{Tomamichel2012,TomamichelLeverrier2017,Wiesemann2026}.

The public reconciliation transcript subtracts at most $\lambda_{{\rm EC},d}$ bits. The verification tag and decision announcements are charged in $\Delta$. Taking the infimum over all $t\in\mathcal Q_d$ ensures that one precommitted $\ell_d$ satisfies the privacy bound on every accepted transcript. Independent two-universal privacy amplification\cite{TomamichelEtAl2011Leftover} extracts that many bits with error at most $\varepsilon_{\rm PA}$ after its term in $\Delta$; verification collision adds at most $\varepsilon_{\rm cor}$ and authentication failure at most $\varepsilon_{\rm auth}$. These operations and abort are contractions of the preceding subnormalised comparison, proving Eq.~\eqref{finite:security-error}.
\end{proof}

For the explicit allocation $\delta=10^{-26}$,
$\varepsilon_{\rm samp}=10^{-24}$ and
$\varepsilon_{\rm ch}=\varepsilon_{\rm PA}=\varepsilon_{\rm cor}
=\varepsilon_{\rm auth}=10^{-12}$, the count allocation
$\varepsilon_{\rm PE}=18\delta$ gives $\Delta=203$ bits and
$\varepsilon_d<8\times10^{-12}$. If authentication consumes
$s_{\rm auth}$ pre-shared secret bits, the newly generated key on
acceptance is $[\ell_d-s_{\rm auth}]_+$; authentication may also be
spent on an aborted block. If $p_{\rm acc}$ is the honest acceptance probability, the expected net production per emitted
pulse is at least $p_{\rm acc}\ell_d/N-s_{\rm auth}/N$. The accepted fixed-length rate $\ell_d/N$ describes the output when the protocol succeeds; the expected net production also includes aborts and authentication consumption.

\subsection{Honest acceptance and finite designs}\label{finite:designs}

Security states what Eve can know when a key is returned. A rate forecast also needs the probability that the specified honest channel returns that key. We define the acceptance region from predicted counts before acquisition. For every expected count $\bar c$, choose an interval from $c^-$ to $c^+$, with $L_h=\ln(10^8)$ setting its tail probability:
\begin{align}\label{finite:honest-box}
c^-&=\max\{0,\lfloor\bar c-\sqrt{2\bar c L_h}\rfloor\},\\
c^+&=\left\lceil\bar c+\sqrt{2\bar c L_h}+\frac23L_h\right\rceil,
\qquad L_h=\ln(10^8).
\end{align}
Under the specified honest count model, each tail is at most $10^{-8}$. Nine observed-count boxes determine the public region $\mathcal Q_d$ for key and matched X-basis gains and disagreements. A tenth box for honest signal-key disagreements determines a decoder radius and its completeness estimate; it is not introduced as an additional security statistic. With twenty box tails and the decoder failure below, the honest acceptance probability is at least $1-21\times10^{-8}$ before authentication failure.

Let $z_\mu^-$ and $z_\mu^+$ bound the honest number of retained signal-key symbols, and let $e_b^U$ be the decoder's allowed disagreement count divided by $z_\mu^-$. One admissible precommitted leakage cap is
\begin{equation}\label{finite:leakage-cap}
\lambda_{{\rm EC},d}=
\left\lceil
f z_\mu^+ H_d^\uparrow(e_b^U)
+\log_2\frac1{\varepsilon_{\rm EC}}
\right\rceil,
\qquad
f=1.1,\quad\varepsilon_{\rm EC}=10^{-8}.
\end{equation}
Alice sends an independent two-universal reconciliation hash of at most this length. Bob searches the stipulated Hamming ball about his record. On the honest good-count event, Alice's word lies in the ball; a union bound over other words makes a wrong hash collision at most $\varepsilon_{\rm EC}$. Separate error verification gives the theorem's correctness bound even when Eve makes the honest radius inapplicable. Thus Eq.~\eqref{finite:leakage-cap} establishes an allowed classical decoder and a charged leakage, without assuming a particular efficient code.

For the four-dimensional design comparison, the honest optical model takes uniform signal noise with error probability $e_{\rm opt}=0.05$, per-mode replacement-background probability $y=10^{-5}$, transmission $\eta(L)=10^{-0.02L}$ and exactly-one-arrival reception. The signal survival probability $a_d$ and conditional signal-error rate $e_{\rm sig}^{D\to d}$ are
\begin{equation}\label{finite:signal-survival}
a_d=1-\frac{D-d}{D-1}e_{\rm opt},
\qquad
e_{\rm sig}^{D\to d}=
\frac{(d-1)e_{\rm opt}}{D-1-(D-d)e_{\rm opt}}.
\end{equation}
In this model, with $\gamma=1-Dy$, the retained detection gain and error gain at source intensity $k$ are
\begin{equation}\label{finite:honest-gains}
Q_k^{(d)}=a_d\gamma k\eta e^{-k\eta}+dy,
\qquad
Q_k^{(d)}E_k^{(d)}
=a_de_{\rm sig}^{D\to d}\gamma k\eta e^{-k\eta}+(d-1)y .
\end{equation}
Here $\eta$ includes the common propagation and mode-independent detection loss before ideal photon-number resolution. The factor $k\eta e^{-k\eta}$ is the probability that exactly one signal photon reaches this counting plane; zero and multiple signal arrivals are rejected. With probability $Dy$, the disjoint replacement branch supplies one uniformly distributed accepted photon, giving the term $dy$ after subset selection. This is the replacement-background model of Section~\ref{sec:decoy-model}, with photon counting after common loss. For the forecast, the surviving signal photon undergoes depolarizing noise with maximally entangled weight $v=1-De_{\rm opt}/(D-1)$ in source replacement. The replacement photon is maximally mixed. The retained states consequently have equal internal bit and phase errors, so Eq.~\eqref{finite:honest-gains} also supplies the expected matched X-basis counts. In the security proof, the phase bound is obtained from the observed matched X-basis counts.

The finite designs use $N=10^{13}$ emitted pulses, vacuum and $\nu=0.1$ decoys, $p_{ZA}=p_{ZB}=0.9$, key-stratum intensity probabilities $(p_{\mu|Z},p_{\nu|Z},p_{0|Z})=(0.8,0.15,0.05)$, and X-basis intensity probabilities $(p_{\mu|X},p_{\nu|X},p_{0|X})=(0.2,0.6,0.2)$. The probability that an X-basis setting matches its subset is $1$ for $d=D$, $1/3$ for $4\to2$ and $1/4$ for $4\to3$. Multiplying Eq.~\eqref{finite:honest-gains} by the predeclared source, basis and matching probabilities and by $N$ gives the expected counts for Eq.~\eqref{finite:honest-box}; the observed counts enter the theorem through Eqs.~\eqref{finite:vacuum-count}--\eqref{finite:phase-entropy}.

For each distance and each separately specified strategy, the design calculation searches the signal intensity over $[0.102,1]$ before acquisition. The allocations above give the maximum distances
\begin{center}
\begin{tabular}{lc}
Strategy & Maximum distance (km)\\
\hline
BB84 & 156.3193\\
$4\to4$ & 161.3282\\
$4\to3$ & 164.0953\\
$4\to2$ & 171.3383
\end{tabular}
\end{center}
At the precision used in the main text these are 156.3, 161.3, 164.1 and 171.3 km. They compare separately optimized acquisition designs. The 31- and 61-point intensity searches give cutoffs agreeing within 0.02 m. A choice within one acquired session uses common precommitted intensities and a shared X-basis acquisition; we construct that protocol next.

\begin{figure}[ht]
\centering
\includegraphics[width=.82\linewidth]{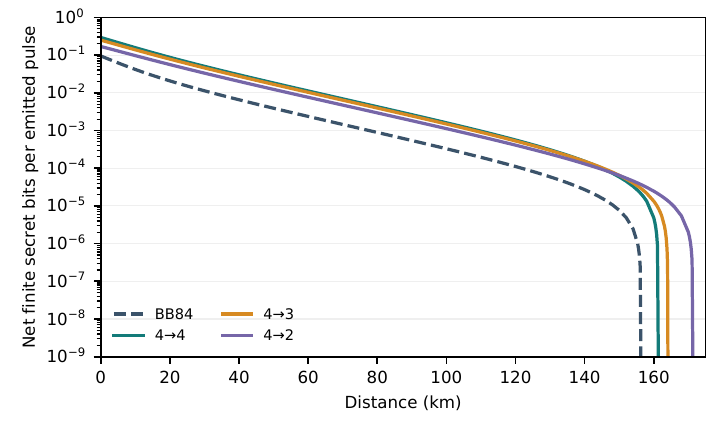}
\caption{Finite-key design forecasts for $N=10^{13}$ pulses and 5\% optical error. The rates include source, basis and X-basis setting-match probabilities, finite estimation costs, reconciliation, verification and 4096 authentication bits. The source intensity is selected separately for each prospective design and distance. These are honest-model fixed-length forecasts under the receiver and decoder assumptions stated above.}\label{finite:figure}
\end{figure}

\FloatBarrier
\subsection{Selection from one acquired record}\label{finite:menu}

The acquisition includes the X-basis settings for every candidate dimension. Their outcomes and a sacrificed key-basis sample determine the final choice of $d$. This choice must precede the subset announcements on the secret positions. Publishing alternative subsets of the same symbol would change its conditional entropy: for $D=4$, two distinct announced pairs containing $X$ have intersection $\{X\}$. We therefore apply only the chosen subset rule to the remaining key.

Before transmission, fix the $K$ candidates
$(d_j,\mathcal Q_j,\lambda_{{\rm EC},j},\ell_j)$, all source probabilities, and a public selection function $f_{\rm sel}$. Alice and Bob independently choose the key basis with probabilities $p_{ZA},p_{ZB}$. Conditional on an X-basis choice, they independently choose family $j$ with probabilities $\alpha_j,\beta_j$, where both distributions sum to one. Within that family they use the matched settings of Section~\ref{sec:protocol}, whose setting-match probability is $m_j$. Alice also independently designates each of her key-basis preparations as a pilot with probability $\rho$, before its symbol and Bob's outcome are known. These pilot rounds are the sacrificed key-basis sample used for selection; they are distinct from the X-basis measurements used to bound the phase error. Pilot and ordinary key preparations use identical states and intensity distributions; the designation is hidden until Bob has fixed all outcomes. The probabilities multiplying the common retained maps are
\begin{equation}\label{finite:campaign-allocation}
g_Z=(1-\rho)p_{ZA}p_{ZB},\qquad
g_P=\rho p_{ZA}p_{ZB},\qquad
g_{X,j}=(1-p_{ZA})(1-p_{ZB})\alpha_j\beta_jm_j.
\end{equation}
In particular, the family allocation and within-family matching are separate costs.

After first sifting, Alice and Bob disclose both symbols of every detected pilot round and remove all pilot rounds from the key. They also disclose the matched X-basis outcomes for every family. Let $T$ contain these data, the settings, intensities and detection record. The rule $f_{\rm sel}(T)$ selects one candidate or aborts. It may use the pilot gains and disagreements and the actual matched X-basis measurements, but no undisclosed key symbol or competing key subset. Only after this selection does Alice independently draw one subset of size $d_j$ containing her symbol at each remaining matched key-basis detection. Bob announces its acceptance flag. The selected retained counts form a further transcript $U_j$; the full estimation transcript is $t_j=(T,U_j)$. If $t_j\notin\mathcal Q_j$, the session aborts without trying another subset dimension. Otherwise it reconciles under the fixed leakage cap, verifies and returns exactly $\ell_j$ bits. Privacy-amplification and verification seeds are fresh and independent.

To apply the fixed-strategy bound after the additional disclosures, fix $j$, condition on the pilot and other-family records, and give all their measured systems to Eve. Local measurements on those positions can leave an arbitrary joint state on the remaining systems, including correlations across all remaining positions. Every X-basis family's average single-photon preparation is $I_D/D$, and within a public subset it is $P_S/d_j$. The deferred single-photon key and family-$j$ X-basis maps on a remaining position are therefore the same map $\mathcal F_j^S$ of Eq.~\eqref{eq:subset-instrument}, multiplied by scalar weights
\begin{equation}
q_Z=g_Zp_{\mu|Z}P_\mu(1),\qquad
q_{X,j}=g_{X,j}\tau_{1|X}
\end{equation}
for signal-key and pooled matched X-basis use. For fixed retained sizes $n,m$, every assignment of these labels has the same factor $q_Z^nq_{X,j}^m$ multiplying the common product of retained maps. Conditional on these sizes and subsets, the partition is uniform even after the other measured systems have been given to Eve. This proves the sampling premise used in Section~\ref{finite:phase}. It also explains why the pilot designation must be independent of the outcomes and why its symbols are discarded.

The random intensity labels on remaining positions are likewise independent conditional on their photon numbers and encoding: the pilot designation is independent of intensity, and the other local measurements act on emitted systems whose conditional states are intensity independent. The count bounds therefore apply, with $g_Z$ and $g_{X,j}$ in the expected counts. The candidate's own X-basis outcomes and counts enter the conditioning registers of the uncertainty relation and privacy amplification. The count and phase failure probabilities bound the whole joint state, including rare transcripts with their original weights. The subnormalised proof of Theorem~\ref{finite:theorem} includes $T$ in Eve's information and removes the bad component before acceptance. It assigns no private term to revealed pilot symbols and conditions the surviving key entropy on their disclosure, so that disclosure is already included in the bound.

For the final comparison, define a protocol $\mathsf P_j$ that makes the identical acquisition and every identical disclosure in $T$, announces the deterministic index $f_{\rm sel}(T)$, and then applies only strategy $j$ to the surviving key. It never announces another strategy's key subsets. Let $\rho_j$ and $\sigma_j$ be its complete real and ideal output states with the same public transcript, and let $\mathcal R_j$ restrict them to the classical event $f_{\rm sel}(T)=j$. On this event the real protocol and $\mathsf P_j$ perform exactly the same operations, including the check of $\mathcal Q_j$ and any abort. The index is a function of already public data and adds no further disclosure. Trace-norm contraction and the triangle inequality give
\begin{equation}\label{finite:menu-error}
\frac12\left\|\rho_{\rm adaptive}-\sigma_{\rm adaptive}\right\|_1
\le\sum_{j=1}^K\frac12\left\|\mathcal R_j(\rho_j-\sigma_j)\right\|_1
\le\sum_{j=1}^K\varepsilon_j .
\end{equation}
The trace norm $\|\cdot\|_1$ measures the distinguishability of the real and ideal outputs. The selected events are disjoint classical branches; the abort-only branch contributes no secrecy error. This bounds the real and ideal outputs including the complete public transcript and abort flag, without dividing by a selection or acceptance probability. One authentication failure for the complete campaign may be added once outside the sum of unauthenticated candidate errors. The intensities, family allocations and output lengths remain the predeclared ones.

\subsection{A finite common-acquisition example}\label{finite:common-example}

We now apply this protocol to one acquisition with fixed source settings and shared X-basis measurements. Fix $N=10^{13}$, $D=4$, $L=150$ km, $\eta=10^{-3}$, $\mu=0.55$, $\nu=0.1$, $\rho=0.01$, $p_{ZA}=p_{ZB}=0.9$, and the same $e_{\rm opt}=0.05$, $y=10^{-5}$, $f=1.1$ and exactly-one-arrival model as Eq.~\eqref{finite:honest-gains}. Key and pilot intensities have probabilities $(0.8,0.15,0.05)$; X-basis intensities have $(0.2,0.6,0.2)$. Both parties allocate their X-basis choices uniformly among $d=2,3,4$. Consequently
\begin{equation}
g_Z=0.8019,\quad g_P=0.0081,\quad
(g_{X,2},g_{X,3},g_{X,4})
=\left(\frac1{2700},\frac1{3600},\frac1{900}\right).
\end{equation}
Each family pays the independent probability $1/9$ of both parties choosing it, as well as $m_2=1/3$, $m_3=1/4$ or $m_4=1$.

All count boxes use Eq.~\eqref{finite:honest-box}. For each candidate, its three key-gain boxes and six matched X-basis boxes define $\mathcal Q_j$; other families' data remain public without constraining this acceptance region. Its decoder radius and leakage cap are fixed by Eq.~\eqref{finite:leakage-cap}. The common raw pilot has six boxes, for the detection and disagreement counts at the three intensities before any subset filtering. The pilot sample supplies a common acceptance check in this example. If its boxes pass, the rule selects the largest predeclared $\ell_j$ among candidates whose own matched X-basis boxes pass, with the smaller $d$ breaking ties. After selection it checks only that branch's retained key-gain boxes.

For this example we use the closed-form limits of Eq.~\eqref{finite:mean-bounds}, $\delta=10^{-28}$ and $\varepsilon_{{\rm samp},j}=10^{-26}$, with
$\varepsilon_{{\rm ch},j}=\varepsilon_{{\rm PA},j}=\varepsilon_{{\rm cor},j}=10^{-13}$.
The per-candidate count allocation is $18\delta$, the overhead is $221$ bits, and authentication for the whole campaign has error $10^{-12}$ and consumes $4096$ bits. Equation~\eqref{finite:menu-error} then gives $\varepsilon_{\rm adaptive}<3\times10^{-12}$. Evaluating the worst endpoints of the fixed boxes gives
\begin{center}
\begin{tabular}{crrrr}
$d$ & $M_1^{(d)L}$ & $m_{1,d}^{L}$ & $e_1^{(d)U}$ & $\ell_d$ (bits)\\
\hline
2 & 1\,932\,063\,875 & 372\,120 & 0.0830641 & 360\,311\,837\\
3 & 1\,984\,055\,835 & 278\,492 & 0.1440776 & 151\,982\,320\\
4 & 2\,036\,162\,667 & 1\,225\,457 & 0.1341674 & 213\,623\,662
\end{tabular}
\end{center}
Each row gives the fixed-strategy key length for the same source settings and X-basis allocation. The ternary row has fewer matched single-photon X-basis rounds than either alternative. Its larger sampling uncertainty raises the phase estimate and reduces its finite key. The X-basis allocation can therefore change the preferred key dimension in a finite session; the asymptotic ordering of Fig.~2 need not persist.

To follow the binary row from counts to key, Eqs.~\eqref{finite:signal-counts} and \eqref{finite:test-counts} give
\begin{equation*}
M_0^{(2)L}=73\,472\,374,\quad M_1^{(2)L}=1\,932\,063\,875,
\qquad m_{1,2}^{L}=372\,120,\quad v_{1,2}^{U}=27\,572.
\end{equation*}
The X-basis disagreement bound is $v_{1,2}^{U}/m_{1,2}^{L}\simeq0.0740944$. The sampling radius in Eq.~\eqref{finite:phase-raw} adds $0.0089697$, giving $e_1^{(2)U}\simeq0.0830641$. Equation~\eqref{finite:privacy} then supplies $1\,207\,816\,380.12$ private bits before reconciliation. Subtracting the leakage cap of $847\,504\,322$ bits and the overhead of $221$ bits, then taking the integer floor, gives $\ell_2=360\,311\,837$ bits. This last step uses the unrounded phase estimate and entropy.

Only the selected row's subsets and retained key counts are disclosed in the adaptive run. For the illustrative integer record obtained by rounding the common pilot and X-basis expectations, the public rule chooses $d=2$. Its retained key counts at $(\mu,\nu,0)$ are $(3\,537\,040\,249,140\,316\,222,8\,019\,000)$; no other subset is announced on these positions. It returns $360\,307\,741$ net bits after authentication, or $3.60308\times10^{-5}$ net bits per emitted pulse. For the fixed full-alphabet protocol on this same campaign the corresponding net length is $213\,619\,566$ bits.

Under the specified honest model, the pilot's six boxes, the binary family's six X-basis count boxes, its three selected key-count boxes and its one decoder-radius box have $32$ tails in total. The binary branch has the largest declared length, so these events force its selection irrespective of the other families' counts. Including the $10^{-8}$ reconciliation failure gives honest acceptance at least $1-33\times10^{-8}$ before authentication failure. The complete probabilities, integer boxes, leakage caps and outputs of this modeled campaign are reproduced by \texttt{supplementary\_code/common\_session.py} in \texttt{supplementary\_data/common\_session\_design.json} and the accompanying CSV tables.

\section{The tolerable optical-error budget}\label{sec:error-budget}

The comparisons at a common optical error isolate the benefit of rejecting wrong outcomes. An implementation raises a further question: how much additional optical error can the larger system tolerate while retaining the reach of BB84? We use the two-decoy source, background and reconciliation model of main Fig.~3.

\subsection{Definition and numerical construction}
Let $\widetilde R_{D,d}(L,e,\mu)$ be the asymptotic two-decoy rate expression of Section~\ref{sec:decoy-model} before negative values are set to zero, including the common acquisition probability $q$. Here $L$ is the fibre length, $e=e_{\rm opt}$ is the optical error before second sifting, and $\mu$ is the signal intensity. For each strategy, its reach is the largest distance approached while the optimized rate remains positive. Maximizing over retained dimensions then gives the largest reach of the $D$-dimensional system. We compare this with BB84 at 1\% optical error:
\begin{align}\label{eq:budget-definition}
 L_{D,d}(e)&=\sup\{L:\sup_{0.1<\mu\le1}\widetilde R_{D,d}(L,e,\mu)>0\},\\
 L_D(e)&=\max_{2\le d\le D}L_{D,d}(e),\qquad
 L_{\rm ref}=L_{2,2}(0.01).\nonumber
\end{align}
The tolerable optical error is the largest $e$ for which $L_D(e)\ge L_{\rm ref}$ in this model. This criterion compares maximum distances; the relative rates at shorter distances are determined by the full rate curves.

All curves use $f=1.1$, vacuum and $\nu=0.1$ decoys, $y=10^{-5}$ per physical mode and $\eta(L)=10^{-0.02L}$. The source intensity is optimized separately for each prospective design. For these parameters the 1\%-error BB84 reference stops at $L_{\rm ref}=183.5384$ km. We evaluate each retained dimension at this reference distance and increase $e$ until the largest optimized rate reaches zero. The binary strategy $D\to2$ attains that boundary for every dimension listed in Table~\ref{tab:error-budgets}.

The full optical-error range extends to $e=(D-1)/D$, where all retained labels are equally likely. To exclude a return to positive key above the boundary, fix the intensity and write $u=Y_{1,d}^L$ and $t=T_{1,d}^{\rm ph,U}$. Both are affine in $e$: the coefficients in Eq.~\eqref{decoy:ab-coefficients} give $u=a_{D,d}\gamma_D A+dby>0$, so clipping is inactive. The function $\log_2d-H_d^\uparrow(t/u)$ is convex in the ratio $t/u$. Multiplying by $u$ preserves convexity jointly in $(u,t)$, since mixing two such pairs mixes their ratios with weights proportional to $u$. The gain-weighted reconciliation entropy is concave in the outcome probabilities, which are also affine in $e$. Its negative and the privacy contribution are therefore convex in $e$, while the vacuum term is constant. Maximizing over intensity and retained dimension preserves this convexity. At $e=(D-1)/D$ the privacy bracket vanishes and the remaining rate is negative. Convexity then keeps the optimized rate below zero between the reported boundary and this endpoint.

We check the distance boundary independently by solving for the distance at which the binary rate vanishes at each reported error budget. These distance roots agree with $L_{\rm ref}$ to better than $10^{-6}$\,km. A numerical scan over $0$--$500$\,km in 2-km steps, including every retained dimension, finds one positive-rate interval at each boundary error. The source code supplies this check alongside the refined roots.

No positive rate is possible beyond this distance range. To see this, use $c=(\mathrm e^\nu-1)/\nu>1$ from Eq.~\eqref{decoy:c-coefficient}. The decoy bounds obey $u\le a_{D,d}\gamma_D\eta+dy\le\eta+dy$ and $t\ge(d-1)cy$. Thus $\eta\le2(c-1)y$ implies $t/u\ge(d-1)/d$ for every $d\ge2$, eliminating the single-photon privacy term. Each retained outcome still has background weight $y$. Adding signal weight cannot decrease its gain-weighted Shannon entropy, whose derivative with respect to an outcome weight $p_i$ is $\log_2(Q/p_i)\ge0$, with $Q=\sum_i p_i$. Reconciliation therefore costs at least $fdy\log_2d$, exceeding the vacuum contribution $\mathrm e^{-\mu}dy\log_2d$. For $\nu=0.1$, the sufficient no-key distances are 299.271\,km at $y=10^{-5}$ and 349.271\,km at $y=10^{-6}$. The numerical distance scan covers the entire range in which key could remain positive.

\begin{table}[ht]
\centering
\caption{Tolerable optical error in the two-decoy replacement model, with $f=1.1$. Each column compares with a BB84 system at the same per-mode background and 1\% optical error. The BB84 reference distance is recomputed for each column. The last column shows the effect of a tenfold reduction in background. All entries are percentages.}\label{tab:error-budgets}
\begin{tabular}{rrr}\toprule
$D$ & $y=10^{-5}$ & $y=10^{-6}$\\\midrule
3 & 1.877 & 1.877\\
4 & 2.654 & 2.654\\
8 & 5.035 & 5.036\\
16 & 7.866 & 7.871\\
32 & 10.557 & 10.572\\
64 & 12.613 & 12.652\\
100 & 13.532 & 13.597\\
169 & 14.252 & 14.368\\
256 & 14.593 & 14.776\\\bottomrule
\end{tabular}
\end{table}

The four- and sixteen-mode systems can therefore tolerate 2.7\% and 7.9\% optical error while matching the reach of BB84 at 1\%. At $D=256$, the tolerable error is 14.6\%. Main Fig.~4 shows the $y=10^{-5}$ column; its shaded region contains errors below this equal-distance boundary. The calculation includes both the retained signal and background in the gains and optimizes the source intensity at each boundary point.

\subsection{Why the budget grows with dimension}
Under uniform optical noise, every specified wrong signal outcome occurs with probability $e/(D-1)$. The binary subset retains all correct outcomes and only one of those wrong outcomes. Its signal retention and conditional signal error are therefore
\begin{equation}\label{eq:binary-optical-error}
 a_{D,2}=1-\frac{D-2}{D-1}e,\qquad
 e_{\rm sig}^{D\to2}=\frac{e}{D-1-(D-2)e}.
\end{equation}
The remaining background is $2y$, independent of $D$. Increasing $D$ therefore reduces the residual signal error while retaining a signal fraction tending to $1-e$. This explains the growing error budget. To obtain the equal-distance boundary, the rate also includes the loss of rejected signal detections and the replacement factor $1-Dy$. These determine how much private key remains after reconciliation, in addition to the conditional error in Eq.~\eqref{eq:binary-optical-error}.

\subsection{Sensitivity to background and reconciliation}
At long distance, $1-e^{-\mu\eta}=\mu\eta+O(\eta^2)$. Writing $\eta=zy$ then makes both the retained signal and background gains proportional to $y$, to leading order. Their error ratios and the sign of the rate depend mainly on $z=\eta/y$. This explains why reducing the background moves the distance boundary much more than it changes the tolerable error.

Reducing $y$ from $10^{-5}$ to $10^{-6}$ moves the BB84 reference from 183.5384 to 233.5381 km. The optical-error budgets change by less than 0.19 percentage points over the dimensions in Table~\ref{tab:error-budgets}; at $D=4$ the change is only 0.00027 points. The small remaining dependence comes from the finite-background replacement factor and the exact coherent-pulse gains.

The reconciliation factor matters more. A larger $f$ increases the cost of each retained error, so the budgets must be recomputed when the implemented error-correction efficiency changes. The BB84 reference distance decreases as well, so the relative optical-error budget can increase even though both systems lose key rate. For example, at $y=10^{-5}$, increasing $f$ from 1.1 to 1.3 changes the four-mode budget from 2.654\% to 2.705\% and the sixteen-mode budget from 7.866\% to 8.541\%. The main figures all use $f=1.1$.

\section{Projections from reported experimental data}\label{sec:experimental-projections}

Measured key-basis errors determine the expected retention and retained error under second sifting. Predicting a secret-key gain additionally requires the retained phase statistics. We use reported experimental data first to evaluate the rejection law, then to set a target for complementary measurements.

\subsection{What the measured key-basis error determines}
For a four-dimensional record reduced to two symbols, let $P_{\rm keep}$ be the probability that a detection survives. Equation~\eqref{eq:retention-law} gives
\begin{equation}\label{eq:four-to-two-projection}
 P_{\rm keep}=1-\frac23E,\qquad E^{(2)}=\frac{E}{3-2E}.
\end{equation}
These expressions hold for any classical error table and give expectations over the fresh random subset choices. Finite processing uses the actual retained record.

Vagniluca \emph{et al.} compared four-dimensional time-bin QKD and three-state BB84 using largely shared hardware\cite{Vagniluca2020TimeBin}. At 25, 65, 105 and 145 km, their four-dimensional key-basis errors were 3.4\%, 3.4\%, 4.9\% and 7.9\%. Table~\ref{tab:reported-retention} applies Eq.~\eqref{eq:four-to-two-projection} to each point.
\begin{table}[ht]
\centering
\caption{Expected classical retention of the reported four-dimensional key record under $4\to2$ second sifting. The key-rate columns are the rates reported for the original protocols, not predicted second-sifted rates.}\label{tab:reported-retention}
\begin{tabular}{rrrrrr}\toprule
$L$ (km)&Raw QBER (\%)&Retained (\%)&Retained QBER (\%)&4D (kbit/s)&BB84 (kbit/s)\\\midrule
25&3.4&97.733&1.160&37&15\\
65&3.4&97.733&1.160&24&12\\
105&4.9&96.733&1.688&5.5&5.1\\
145&7.9&94.733&2.780&0.42&0.53\\\bottomrule
\end{tabular}
\end{table}
At 145\,km, second sifting would retain 94.7\% of these detections while reducing the key-basis error from 7.9\% to 2.8\%. The reported rates in the last two columns provide the short- and long-distance comparison in the main text. The original protocols used different quantum-state clocks, 297.5 MHz for four dimensions and 595 MHz for qubits, as well as their own source and basis settings. Their observed rate crossover therefore includes these acquisition choices. Comparing retained dimensions on a single acquired record keeps the source and setting probabilities fixed.

The separate 10-dB finite-key session of dos Santos \emph{et al.}\ used superconducting detectors and $6.13\times10^9$ emitted pulses\cite{dosSantos2026}. It reported 80,904,263 signal-key detections and 1,703,281 errors. From the count ratio, Eq.~\eqref{eq:four-to-two-projection} gives expected retention 98.5965\% and retained bit error 0.7118\%. This session is distinct from the installed-link InGaAs operating points considered next.

\subsection{A model projection for the installed link}
Table IV of Ref.~\cite{dosSantos2026} records the signal intensity, signal gain and QBER, and the single-photon gain and error bounds obtained with InGaAs detectors. Table~\ref{tab:hardware-inputs} gives their central values. The 10.70-dB point is the installed 1.3-km Physics-to-Engineering (PtE) link. The 14.00-dB point uses additional channel attenuation: although its Table IV heading is ``Sim.'', the source's Fig.~5 and accompanying discussion identify it as recorded experimental data. The projection sets $f=1.05$ and uses the central per-mode dark-count probability $P_{\rm dark}=3.81\times10^{-6}$. The value $f=1.05$ is listed for the source's separate finite-key session; here it is a reconciliation assumption for the comparison.
\begin{table}[ht]
\centering\small
\caption{Central InGaAs inputs from Table IV of Ref.~\cite{dosSantos2026}. The last row is an added-attenuation point. $R_4^{\rm reported}$ is the reported asymptotic four-dimensional rate in bits per pulse.}\label{tab:hardware-inputs}
\begin{tabular}{rrrrrrr}\toprule
Loss (dB)&$\mu$&$Q_\mu$&$E_\mu$&$Q_1^L$&$e_1^U$&$R_4^{\rm reported}$\\\midrule
2.16&0.2673&0.003250&0.1151&0.002450&0.1108&$8.77\times10^{-4}$\\
9.36&0.2409&0.000571&0.1195&0.000434&0.1127&$1.64\times10^{-4}$\\
10.70&0.2658&0.000467&0.1417&0.000344&0.1233&$6.04\times10^{-5}$\\
14.00&0.2051&0.000178&0.1639&0.000134&0.1536&$8.62\times10^{-6}$\\\bottomrule
\end{tabular}
\end{table}

The reported variation matters for interpreting these inputs. At PtE the source gives $E_\mu=0.1417\pm0.0255$, $e_1^U=0.1233\pm0.0752$ and $R_4^{\rm reported}=(6.04\pm13.5)\times10^{-5}$. Table IV does not specify a confidence level or the joint distribution of these quantities. We therefore use its central values to identify an experimental target; a statistical comparison requires the underlying joint observations, since the original and second-sifted rates are calculated from the same acquisition.

To transform the measured key gain and error at each central operating point, write the classical retention and error maps as
\begin{equation}
 k_d(e)=1-\frac{4-d}{3}e,\qquad
 e_d(e)=\frac{(d-1)e}{3-(4-d)e}.
\end{equation}
The observed key-basis quantities transform according to the exact classical law, $Q_{\mu,d}=Q_\mu k_d(E_\mu)$ and $E_{\mu,d}=e_d(E_\mu)$. The internal phase statistics of the second-sifted subsets were not reported. For this projection, we model the single-photon state as isotropic, as in Section~\ref{sec:symmetric}, using $e_1^U$ as its common full-alphabet key and phase error. The subset filter preserves this form and gives
\begin{equation}\label{eq:hardware-phase-model}
 Q_{1,d}^L=Q_1^Lk_d(e_1^U),\qquad
 e_{1,d}^U=e_d(e_1^U),\qquad
 Q_{0,d}=dP_{\rm dark}e^{-\mu}.
\end{equation}
The superscripts $L$ and $U$ refer to the lower and upper bounds reported for the full alphabet. Equation~\eqref{eq:hardware-phase-model} assigns them to the retained subsets using this isotropic-state model. To establish the corresponding bounds from a new acquisition, the retained decoy counts determine the single-photon yield and the subset-matched complementary counts determine its phase error, as derived in Sections~\ref{sec:protocol} and~\ref{sec:finite-security}.

The assigned vacuum and single-photon quantities determine the privacy contribution; reconciliation costs the entropy of all retained signal-key detections. Their difference, before the common acquisition normalization, is
\begin{equation}
 F_d=Q_{0,d}\log_2d+Q_{1,d}^L[\log_2d-H_d^{\uparrow}(e_{1,d}^U)]
       -1.05Q_{\mu,d}H_d(E_{\mu,d}).
\end{equation}
At these central points $F_4>0$. We normalize every retained dimension to the reported full-alphabet rate using the common positive scale factor $R_4^{\rm reported}/F_4$:
\begin{equation}\label{eq:hardware-normalization}
 \widehat R_d=R_4^{\rm reported}\frac{F_d}{F_4}.
\end{equation}
The normalization fixes the reported $d=4$ rate as the reference. Under the stated second-sifting model, the retained-dimension rates are
\begin{center}
\begin{tabular}{rrrr}\toprule
Loss (dB)&Reported $4\to4$&Projected $4\to3$&Projected $4\to2$\\\midrule
2.16&$8.77\times10^{-4}$&$1.0660\times10^{-3}$&$9.3528\times10^{-4}$\\
9.36&$1.64\times10^{-4}$&$1.9341\times10^{-4}$&$1.6722\times10^{-4}$\\
10.70&$6.04\times10^{-5}$&$1.0572\times10^{-4}$&$1.0775\times10^{-4}$\\
14.00&$8.62\times10^{-6}$&$2.8644\times10^{-5}$&$3.3777\times10^{-5}$\\\bottomrule
\end{tabular}
\end{center}
At 10.70 dB, the central-value model predicts increases of 75.03\% for $4\to3$ and 78.39\% for $4\to2$. It uses $f=1.05$, rather than the $f=1.1$ comparison of main Figs.~2--4, and leaves the acquisition normalization fixed. A new experiment must include the probabilities assigned to its X-basis settings when converting the retained-key expression into bits per emitted pulse.

\subsection{Phase-error targets at the installed-link operating point}
The projection also gives a concrete target for the complementary measurement: how small must the retained phase bound be to improve the full-alphabet rate? Keep the original full-alphabet rate numerator $F_4$ fixed. For $d=2,3$, keep $f=1.05$ and $Q_{0,d}$, $Q_{1,d}^L$, $Q_{\mu,d}$ and $E_{\mu,d}$ at their modeled central values, but replace the assigned phase error by a variable upper bound $\phi$. The rate numerator becomes
\begin{equation}\label{eq:hardware-variable-phase}
 F_d(\phi)=Q_{0,d}\log_2d+Q_{1,d}^L[\log_2d-H_d^{\uparrow}(\phi)]
       -fQ_{\mu,d}H_d(E_{\mu,d}).
\end{equation}
Since the common scale factor in Eq.~\eqref{eq:hardware-normalization} is positive, improvement requires $F_d(\phi)>F_4$. Isolating the entropy term gives
\begin{equation}\label{eq:hardware-phase-target}
 H_d^{\uparrow}(\phi)<\log_2d+
 \frac{Q_{0,d}\log_2d-fQ_{\mu,d}H_d(E_{\mu,d})-F_4}{Q_{1,d}^L}.
\end{equation}
For the PtE inputs, inversion of the increasing entropy on $0\leq\phi\leq(d-1)/d$ gives
\begin{center}
\begin{tabular}{lrr}\toprule
 & $4\to2$ & $4\to3$\\\midrule
Assigned phase error (\%) & 4.4781 & 8.5723\\
Phase error at equal rate (\%) & 8.3043 & 11.8688\\
Projected rate / full-alphabet rate & 1.78387 & 1.75027\\\bottomrule
\end{tabular}
\end{center}
With the other projected quantities fixed, phase bounds below 8.30\% and 11.87\% give binary and ternary rates above the full-alphabet rate, respectively. These asymptotic targets use the projected single-photon yields. In an acquired record, both those yields and the phase bounds must be estimated from the matched data.

\subsection{Three phase masks for binary X-basis measurements}\label{sec:hardware-pair-tests}
The four-core architecture offers a simple way to measure the missing binary phase statistics. Its key states are equal-amplitude core superpositions, so a pair of logical key states need not occupy only two physical cores. We seek phase settings that mix only the two logical symbols in each pair. To express physical core phases in that logical basis, use the balanced four-port convention of the Methods in Ref.~\cite{Guerrero2026}. Let $H$ be the balanced four-port transformation and $\ket{z_j}$ its key state with analyzer label $j\in\{0,1,2,3\}$. Rows follow physical-core order $(0,1,2,3)$; columns label these key states:
\begin{equation}\label{eq:hardware-hadamard}
 H=\frac12\begin{pmatrix}
 1&1&1&1\\1&-1&1&-1\\1&1&-1&-1\\1&-1&-1&1
 \end{pmatrix},\qquad \ket{z_j}=H\ket j.
\end{equation}
Relative to Eq.~(8) of Ref.~\cite{dosSantos2026}, our analyzer labels $(0,1,2,3)$ correspond to $(0,2,1,3)$; this exchanges ports 1 and 2 before assigning logical outcomes.

Represent the labels by the two-bit strings $00,01,10,11$. Each nonzero label $g=1,2,3$ pairs $j$ with $j\mathbin{\mathrm{xor}}g$, where $\mathrm{xor}$ means bitwise addition modulo two. The permutation $P_g\ket j=\ket{j\mathbin{\mathrm{xor}}g}$ exchanges the two symbols in each pair. To mix only these symbols with equal amplitudes, we seek a physical phase mask whose action in the logical basis is $(I+iP_g)/\sqrt2$, with $I$ the four-dimensional identity. The Hadamard matrix turns a diagonal pattern of signs into precisely this pair exchange. For core label $a$, the required signs are $\chi_g(a)=2H_{g,a}=(-1)^{g\cdot a}$, with the bit dot product taken modulo two. They select two physical phases differing by $\pi/2$:
\begin{equation}
 D_g=\operatorname{diag}_a\!\left(e^{i\pi\chi_g(a)/4}\right)
     =\frac{I+i\operatorname{diag}(\chi_g)}{\sqrt2}.
\end{equation}
The Hadamard columns diagonalize these pair exchanges: $H^\dagger\operatorname{diag}(\chi_g)H=P_g$. Transforming the mask back to the logical basis therefore mixes only the paired symbols. Denote the resulting X-basis state by $\ket{t_j^{(g)}}$:
\begin{equation}\label{eq:hardware-pair-mask}
 H^\dagger D_gH=\frac{I+iP_g}{\sqrt2},\qquad
 \ket{t_j^{(g)}}=D_g\ket{z_j}
   =\frac{\ket{z_j}+i\ket{z_{j\mathbin{\mathrm{xor}}g}}}{\sqrt2}.
\end{equation}
For either logical pair $\{j,k\}$ with $k=j\mathbin{\mathrm{xor}}g$, the states $\ket{t_j^{(g)}}$ and $\ket{t_k^{(g)}}$ are $(\ket{z_j}\pm i\ket{z_k})/\sqrt2$ up to an overall phase. They are orthonormal, lie in the retained two-state subspace, and have squared overlap $1/2$ with either key state. They consequently supply the same complementarity constant as the real binary X basis in Section~\ref{sec:protocol}. Every physical core amplitude still has modulus $1/2$.

Removing the common phase $\pi/4$ from $D_g$ gives the preparation settings in Table~\ref{tab:hardware-pair-masks}. Alice adds the listed phases to those of the key column $\ket{z_j}$; Bob applies the opposite phases before the balanced analyzer. Its output is then port $j$, because $H^\dagger D_g^\dagger\ket{t_j^{(g)}}=\ket j$ up to a global phase.

\begin{table}[ht]
\centering
\caption{Relative phase settings on physical cores $(0,1,2,3)$ for the binary X-basis measurements in the convention of Eq.~\eqref{eq:hardware-hadamard}. Each setting tests two disjoint pairs.}\label{tab:hardware-pair-masks}
\begin{tabular}{cll}\toprule
$g$ & Key-state pairs & Alice's added phases\\\midrule
1 & $\{0,1\},\{2,3\}$ & $(0,-\pi/2,0,-\pi/2)$\\
2 & $\{0,2\},\{1,3\}$ & $(0,0,-\pi/2,-\pi/2)$\\
3 & $\{0,3\},\{1,2\}$ & $(0,-\pi/2,-\pi/2,0)$\\\bottomrule
\end{tabular}
\end{table}

For the security analysis, the source-replacement description uses Alice's half of a maximally entangled state to prepare the transmitted system. Projecting her half onto $\ket{t_j^{(g)*}}$ prepares $\ket{t_j^{(g)}}$ for Bob; the star denotes complex conjugation in the real core basis. With Bob's inverse mask, an undisturbed round then has matching labels, as required by the phase-error definition. Applying Alice's mask also at Bob would exchange the two outcome labels in each pair, since $H^\dagger D_g^2H=iP_g$.

The three partitions cover all six unordered pairs once. Uniform choice of Bob's setting gives a matching probability $1/3$ within this binary X-basis family. Its allocation among the acquisition's other settings enters the finite-count analysis. This synthesis uses selectable relative phases on two arms for each setting, available in the independently modulated architecture of Ref.~\cite{dosSantos2026}. It requires calibration of the new quarter-wave settings and the common accepted-state filter in Section~\ref{sec:protocol}. With these binary settings and the full-alphabet X basis included in one acquisition, Alice and Bob can choose between $4\to2$ and $4\to4$ afterwards.

To see which optical controls this construction requires, compare it with the single-modulator receiver of Ref.~\cite{Guerrero2026}, which has one actively driven arm. If that arm acquires phase $\theta$, let $\ket u$ be the normalized uniform superposition of logical key labels. The arm then acts as
\begin{equation}
 H^\dagger\operatorname{diag}(e^{i\theta},1,1,1)H
 =I+(e^{i\theta}-1)\ket u\bra u,
 \qquad \ket u=\tfrac12(1,1,1,1)^{\mathsf T}.
\end{equation}
For a nontrivial phase, all off-diagonal entries are nonzero, so this operation cannot isolate the two disjoint pairs in Eq.~\eqref{eq:hardware-pair-mask}. Realizing these X-basis measurements on that receiver requires additional selectable relative-phase control. A ternary retained subset requires its own complementary measurement construction.

\subsection{From the projection to an experimental key}
An experimental acquisition records intensity-resolved key outcomes together with complementary outcomes on the candidate subsets. The latter determine the internal phase errors that Eq.~\eqref{eq:hardware-phase-model} assumes. Receiver characterization must establish the common accepted-state filter used in Section~\ref{sec:protocol}, or an equivalent optical reduction. The retained counts then enter the finite decoy and sampling bounds of Section~\ref{sec:finite-security}; measured leakage, verification and authentication costs determine the net key length.

The acquisition time also sets the scale of the finite experiment. The $N=10^{13}$ design considered here takes 57.9 days at the demonstrated 2-MHz pulse clock of Ref.~\cite{dosSantos2026}, before calibration and acquisition overhead. That source identifies operation up to 500 MHz as a possible electronics upgrade; at this assumed clock the same pulse budget takes 5.56 hours. The setting probabilities and accepted acquisition windows determine how many of those pulses contribute to each key and X-basis record.

Time-bin, spatial-mode and multicore-fibre implementations provide platforms on which to make these measurements\cite{Vagniluca2020TimeBin,Zahidy2024DeployedHDQKD,dosSantos2026,Guerrero2026}.

\section{Second sifting enables forward one-way key extraction}\label{sec:activation}

Error rejection can do more than improve an already positive key rate. We give a six-dimensional state from which Alice and Bob cannot extract secret key using communication only from Alice to Bob. Second sifting, including Bob's acceptance message, selects two-dimensional pairs with a positive one-way key rate. The example uses a source of entangled pairs; Section~\ref{sec:finite-security} treats the weak-coherent-pulse implementation. Throughout this section, rates are per original pair measured in the matching key basis. A rate per emitted pair also includes the probability of choosing that basis.

\subsection{A state with no forward one-way secret key}
To exclude every forward one-way protocol, we construct a symmetric extension: a tripartite state in which Eve's system $B'$ has the same joint state with Alice as Bob's system $B$. Eve can then imitate Bob's response to Alice's public messages~\cite{moroder2006,myhr2009}.

We use an isotropic state, a mixture of a maximally entangled pair and white noise. Its visibility $v\in[0,1]$ is the weight of the maximally entangled component; the white-noise fraction is $1-v$. With $I_{D^2}$ denoting the identity on the joint $D\times D$ system, the state is
\begin{equation}\label{eq:isotropic-six}
 \rho_D(v)=v\proj{\Phi_D}+(1-v)\frac{I_{D^2}}{D^2},\qquad
 \ket{\Phi_D}=\frac1{\sqrt D}\sum_{i=0}^{D-1}\ket{i,i}.
\end{equation}
White noise gives independent uniform outcomes, so the error probability in matching key bases is $(1-v)(D-1)/D$. We choose $D=6$ and $v=4/7$: this state has the symmetric extension constructed below, while its retained pairs will have sufficiently little noise to yield key. Its white-noise fraction is $3/7$, and its key-basis error is $5/14$.

For general $D$, form vectors $\ket{\psi_k}$, $k=0,\ldots,D-1$, invariant under exchange of $B$ and $B'$. Their outer products define a positive operator $\Omega_{ABB'}$, with normalization chosen so that it has unit trace:
\begin{equation}\label{eq:explicit-extension}
 \ket{\psi_k}_{ABB'}=
 \frac{\sum_{i=0}^{D-1}(\ket{i,i,k}+\ket{i,k,i})}
 {\sqrt{2D(D+1)}},\qquad
 \Omega_{ABB'}=\sum_{k=0}^{D-1}\proj{\psi_k}.
\end{equation}
Exchanging $B$ and $B'$ interchanges the two sums, leaving each vector unchanged. Each sum contains $D$ orthogonal unit vectors, and the two sums share only $\ket{k,k,k}$. Their squared norms are therefore $D$ and their inner product is one. The numerator has squared norm $2D+2$, giving $\langle\psi_k|\psi_k\rangle=1/D$ and, after summing over the $D$ values of $k$, $\Tr\Omega=1$.

We next compute the Alice--Bob marginal by tracing out $B'$. Write $u_k=\sum_i\ket{i,i,k}$ and $w_k=\sum_i\ket{i,k,i}$. In $u_k$, the third register has the fixed label $k$, so tracing it out preserves every coherence between $\ket{i,i}$ and $\ket{j,j}$. In $w_k$, that register carries $i$, so the trace removes terms with $i\ne j$. The cross term survives only when the third-register labels match. Summing these three contributions over $k$ gives
\begin{align}
 \sum_k\Tr_{B'}\proj{u_k}&=D^2\proj{\Phi_D},&
 \sum_k\Tr_{B'}\proj{w_k}&=I_{D^2},\\
 \sum_k\Tr_{B'}\ket{u_k}\!\bra{w_k}&=D\proj{\Phi_D}.
\end{align}
The adjoint cross term contributes the same projector. Dividing by the denominator in Eq.~\eqref{eq:explicit-extension} therefore yields
\begin{equation}\label{eq:extension-marginal}
 \Tr_{B'}\Omega=
 \frac{D+2}{2(D+1)}\proj{\Phi_D}
 +\frac{I_{D^2}}{2D(D+1)}.
\end{equation}
This is $\rho_D(v)$ with $v=(D+2)/[2(D+1)]$, hence $v=4/7$ when $D=6$. The same marginal appears on $AB'$. This extension is also the one associated with symmetric universal cloning\cite{Werner1998}.

Suppose now that Eve holds $B'$. Alice's local operations and public messages act in exactly the same way on her correlations with $B$ and $B'$. Eve can apply Bob's decoding map to $B'$ after receiving those messages. If Bob can recover Alice's final key reliably, Eve can do so with the same probability, which excludes a secret key. For any number $n$ of independent input pairs, $\Omega^{\otimes n}$ extends $\rho_D(v)^{\otimes n}$, so the argument includes collective local processing of arbitrarily many pairs. Thus the forward one-way secret-key rate of $\rho_6(4/7)$ is zero.

\subsection{The retained pairs have a positive rate}
For $6\to2$ second sifting, Alice uses all $\binom62=15$ pairs. Each symbol occurs in five pairs, so her instrument is $A_S=P_S/\sqrt5$, as in Eq.~\eqref{eq:subset-operators}. Bob accepts the pair with $P_S$ and returns the acceptance flag to Alice. This return message makes the selection two-way; the subsequent key extraction uses communication only from Alice to Bob. The unnormalized accepted state for any fixed pair is
\begin{equation}\label{eq:six-filter}
 \sigma^S=\frac15(P_S\otimes P_S)\rho_6(4/7)(P_S\otimes P_S).
\end{equation}
The maximally entangled state has equal weight on six perfectly correlated symbols, so two of them retain a fraction $2/6$. White noise is uniform and independent on the two systems, so restricting both outcomes retains a fraction $(2/6)^2$. Their weighted sum, including Alice's probability factor $1/5$, is
\begin{equation}
 \Tr\sigma^S=\frac15\left(\frac47\frac26+
 \frac37\frac4{36}\right)=\frac1{21}.
\end{equation}
All fifteen announcements therefore give total acceptance $15/21=5/7$. The entangled contribution before Alice's factor is $(4/7)(2/6)=4/21$, while the noise contribution is $(3/7)(2/6)^2=1/21$. Their ratio is $4:1$, so normalization gives visibility $4/5$. Relabelling the two retained symbols gives the same state for every announced pair:
\begin{equation}\label{eq:retained-isotropic}
 \rho_2(4/5)=\frac45\proj{\Phi_2}+\frac15\frac{I_4}{4}.
\end{equation}
The pure component has no disagreement in either the key basis or the conjugate complementary bases. The white-noise fraction is now $1/5$ and disagrees with probability $1/2$, giving $e_Z=e_{\rm ph}=1/10$. Each accepted pair therefore contributes $1-h_2(e_{\rm ph})$ private bits before reconciliation, which costs $f h_2(e_Z)$ bits. Here $h_2$ is the binary entropy defined in Section~\ref{sec:protocol}. Multiplying by the acceptance probability $5/7$, with $f=1.1$, gives the rate per original matched key-basis pair:
\begin{equation}\label{eq:six-rate}
 R_{6\to2}\ge\frac57\left[1-h_2(0.1)-1.1h_2(0.1)\right]
 =0.0107923\ldots>0.
\end{equation}
The factor $5/7$ includes the probability that a pair is retained. Every announced subset produces the same normalized state, so the rate holds after conditioning on the public subset.

Bob's acceptance message makes this positive rate possible. Alice's subset announcement acts on her share and preserves the symmetry between $B$ and $B'$. Bob's return message conditions the state on his own outcome surviving, so the retained state need no longer have that symmetry. The five pair matchings for $D=6$ constructed in Section~\ref{sec:protocol} supply the complementary measurements needed to estimate its phase error. Once these measurements and second sifting are complete, the remaining error correction and privacy amplification use forward communication only.

\bibliographystyle{naturemag}
\bibliography{mainbib_v2}